\PassOptionsToPackage{hyperfootnotes=false}{hyperref}
\documentclass{IEEEtaes}

\usepackage{amsmath,amssymb,amsfonts}
\usepackage{array,booktabs,bm,makecell}
\usepackage{cite}
\usepackage{color}
\usepackage{graphicx}
\usepackage{dblfloatfix}
\usepackage{url}
\usepackage{algorithm}
\usepackage{algorithmic}
\usepackage{float}
\usepackage{placeins}
\usepackage{needspace}
\hypersetup{hypertexnames=false,allcolors=black,
  pdftitle={RaDiGen: Radar Data Generation via Multi-Channel Conditional Diffusion},
  pdfauthor={Anming Bai, Wei Ren, Huageng Liu, Shaoqiang Chang, Quanhua Liu}}

\newcommand{\STFT}{\mathrm{STFT}}
\newcommand{\E}{\mathbb{E}}

\usepackage{etoolbox}
\makeatletter
\def\ps@plain{%
  \let\@oddhead\@empty
  \let\@evenhead\@empty
  \def\@oddfoot{\hfil\normalfont\small\thepage\hfil}%
  \let\@evenfoot\@oddfoot}
\patchcmd{\maketitle}
  {\oldfootnoterule 0018-9251\ \copyright\ \@pubyear\ IEEE}
  {}{}{\ClassError{IEEEtaes}{Preprint title-page patch failed}{}}
\makeatother
\DeclareRobustCommand{\sci}[2]{\ensuremath{#1\times10^{#2}}}
\graphicspath{{figures/}{./}}

\begin{document}
\color{black}
\raggedbottom

\title{\texorpdfstring{RaDiGen: Radar Data Generation via Multi-Channel Conditional Diffusion}{RaDiGen: Radar Data Generation via Multi-Channel Conditional Diffusion}}

\author{Anming Bai}
\affil{School of Information and Electronics, Beijing Institute of
Technology, Beijing, China}

\author{Wei Ren}
\affil{Department of Computer Science, City University of Hong Kong, Hong Kong SAR, China}

\author{Huageng Liu}
\affil{School of Mathematics and Statistics, Beijing Institute of
Technology, Beijing, China}

\author{Shaoqiang Chang}
\affil{School of Information and Electronics, Beijing Institute of
Technology, Beijing, China}

\author{Quanhua Liu}
\affil{School of Information and Electronics, Beijing Institute of
Technology, Beijing, China}

\receiveddate{}

\corresp{\textit{(Corresponding author: Wei Ren.)}}

\authoraddress{Anming Bai, Quanhua Liu, and Shaoqiang Chang are with
the School of Information and Electronics, Beijing Institute of
Technology, Beijing, China (e-mail: 3220260952@bit.edu.cn;
liuquanhua@bit.edu.cn; shaoqiangchang@bit.edu.cn).
Huageng Liu is with
the School of Mathematics and Statistics, Beijing Institute of Technology,
Beijing, China (e-mail: jeremy\_liuhg@bit.edu.cn).
Wei Ren is with 
the Department of Computer Science, City University of Hong Kong, Hong Kong SAR, China (e-mail: weiren\_thu@163.com).}

\maketitle

\begin{abstract}
Data-driven methods for radar applications such as human sensing need data across diverse targets and environments, and the cost of collecting these data motivates research on raw complex radar data generation.
Existing approaches mainly fall into two categories: direct generation of raw complex radar data and generation of intermediate representations.
Direct generation involves learning the relationship between target conditions and the high-dimensional physical information in complex radar data.
Intermediate representations, however, may omit information needed to reconstruct the original data.
The challenge is to reduce learning task complexity while preserving as much of the physical information in the raw data as possible.
To address this challenge, we propose RaDiGen, a radar data generation framework based on multi-channel conditional diffusion.
The framework uses a domain transformation to facilitate learning.
It also investigates the conditions for recovering data in the original signal domain.
It consists of three modules: preprocessing, conditional generation, and complex radar data reconstruction.
First, preprocessing applies the short-time Fourier transform (STFT) along slow time separately in each range bin to preserve range information in the intermediate representation.
Then, a multi-channel conditional diffusion model with a U-Net denoiser jointly generates data for all range channels under a shared condition label.
Finally, the reconstruction module uses inverse transforms to estimate complex radar data and examines the information needed for recovery.
On human motion data, the generated intermediate representations achieve a mean structural similarity index (SSIM) of 0.8149.
This work offers a new approach to radar data generation, with potential to supplement measured data for underrepresented target conditions.
\end{abstract}

\begin{IEEEkeywords}
Conditional diffusion, micro-Doppler, multi-channel generation, radar data generation.
\end{IEEEkeywords}

\section{INTRODUCTION}

Data-driven radar applications need data that cover a range of targets and environments.
Collecting such data is costly, which motivates research on raw complex radar data generation.
Different task-specific representations can be derived from the same raw complex samples.
For example, human activity recognition can use features derived from range and Doppler information \cite{li2024dualstream,ding2025multispectrogram}.
Millimeter-wave radar also supports noncontact multipoint vital sign monitoring \cite{ren2025multipointvital}.
The same type of input also supports standard range--Doppler processing for estimating target range and radial velocity \cite{richards2014radar}.
In pulse-Doppler radar, iterative reconstruction from compressed measurements has been used to suppress range ambiguity \cite{li2025iterativeecho}.

\subsection{Research Problem}

\begin{figure*}[!t]
\centering
\includegraphics[width=0.98\textwidth]{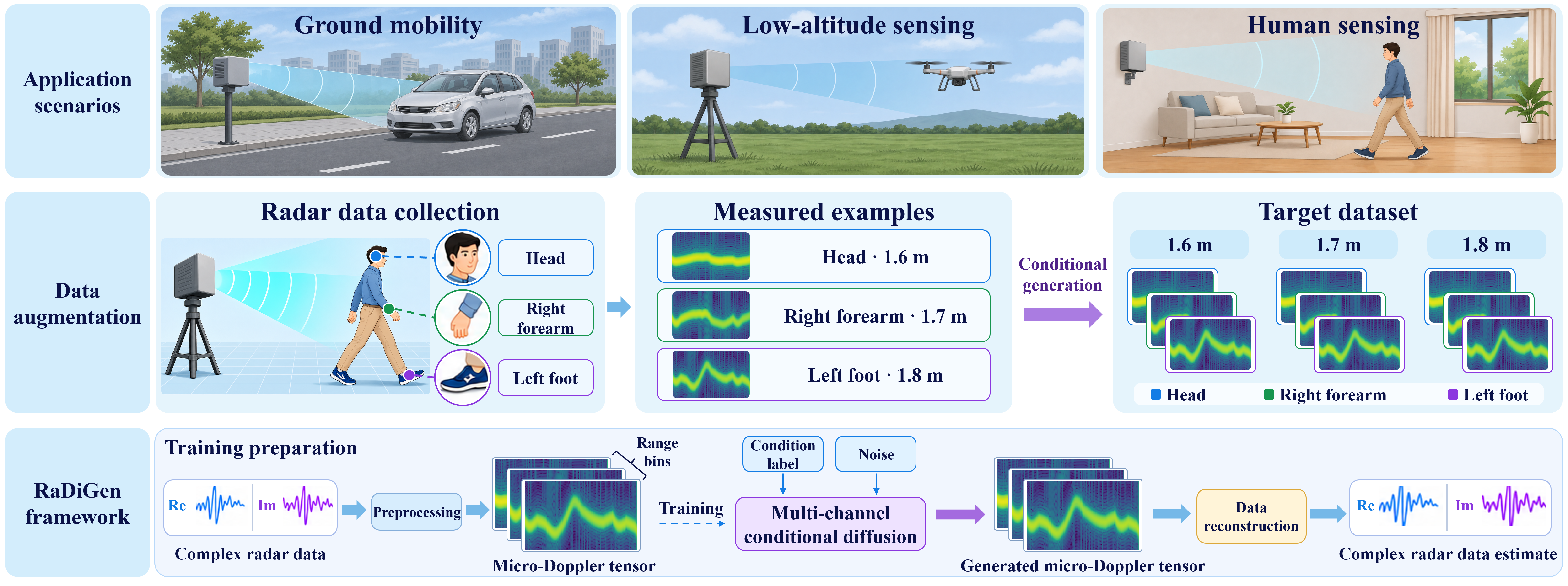}
\caption{From top to bottom, the three rows show radar applications, the motivation for augmenting limited measurements across body parts and target heights, and the RaDiGen framework.}
\label{fig:scenario}
\end{figure*}

How can an intermediate representation reduce the complexity of the learning task while retaining as much physical information as possible for complex radar data reconstruction?
This question concerns both the generation of intermediate representations and the reconstruction of complex radar data.
Here, the original sampling domain refers to the dechirped complex samples of a frequency-modulated continuous-wave (FMCW) radar, indexed by fast time and slow time.
We study this question using human motion data (Fig.~\ref{fig:scenario}), where the motion of different body segments produces time-varying Doppler signatures \cite{chen2006microdoppler,vandorp2003walk}.
Each sample is associated with a condition label that specifies the body part, motion, and observation conditions.
In the base dataset, walking speed is tied to body height.

\subsection{Motivation}

Direct generation involves learning the relationship between target conditions and the high-dimensional physical information in complex radar data.
Physics-informed diffusion for complex radar sea clutter is one example of direct generation \cite{li2025clutterdiffusion}.
Methods that generate intermediate representations can use a format tailored to a sensing task, such as micro-Doppler spectrograms for human motion data augmentation \cite{erol2019ganaug,alnujaim2019igarss,alnujaim2020gan}.
Their outputs may omit information needed to reconstruct the original data.

This study aims to simplify model learning for raw radar data generation.
We convert raw radar data into an intermediate representation while retaining as much physical information as possible.
The representation organizes the data for conditional generation, while reconstruction examines which information is needed to recover complex radar data.

\subsection{\texorpdfstring{Technical Challenges}{Technical Challenges}}

The first challenge is to preserve physical information in both representation construction and raw data reconstruction.
The second challenge is to learn the relationship between a condition label and the complete intermediate representation of a radar sample.
Processing the data separately for each range bin avoids information loss caused by range aggregation.
Data from all range bins of a sample form one intermediate representation.
The model learns to generate this representation given a single condition label.

\subsection{Contributions}

Motivated by the goal of simplifying the learning task, we propose RaDiGen, a radar data generation framework that constructs an intermediate representation, learns its conditional distribution, and examines its use for complex echo reconstruction.
Our specific contributions are as follows:

\begin{itemize}
\item \textbf{Intermediate representation construction.}
To organize complex radar data for model learning, we construct an intermediate representation by applying the short-time Fourier transform (STFT) separately to each range-bin signal.
Keeping the results in separate channels avoids the information loss caused by range aggregation.
\item \textbf{Conditional generation.}
The conditional generation module uses a multi-channel conditional diffusion model with a U-Net denoiser.
We train the model on complete samples and jointly generate data for all range channels under a shared condition label.
Experiments evaluate generation quality, magnitude and range-channel energy fidelity, and generalization across physical conditions.

\item \textbf{Complex radar data reconstruction.}
To examine the use of the intermediate representation for complex radar data reconstruction, we specify the inverse processing steps and analyze the theoretical conditions for recovery.
Experiments with reference phase quantify how errors in the generated magnitudes affect reconstruction in the original sampling domain.
Experiments with estimated phase assess reconstruction when reference phase is unavailable.
\end{itemize}

The remainder of this paper is organized as follows.
Section~\ref{sec:related} reviews related work.
Section~\ref{sec:model} presents the framework and problem formulation.
Sections~\ref{sec:diffusion} and~\ref{sec:recover} present the multi-channel conditional diffusion model and phase retrieval and inverse transforms, respectively.
Sections~\ref{sec:setup} and~\ref{sec:results} describe the experimental setup and results.
Section~\ref{sec:conclusion} concludes the paper.

Table~\ref{tab:notation} summarizes the principal symbols.
The indices $r$, $m$, and $n$ denote range bin, Doppler bin, and slow-time frame, respectively.
A hat denotes an estimated or generated quantity.

\begin{table}[!t]
\caption{Principal Notation}
\label{tab:notation}
\centering
\tablefont
\noindent\makebox[\columnwidth][c]{%
\begin{tabular}{@{}cc@{}}
\toprule
Symbol & Meaning\\
\midrule
$\bm X$ & \makecell[c]{Dechirped complex fast-time/slow-time\\radar data}\\
$\bm Y$ & Range-bin slow-time signals\\
$\bm S$, $\bm\Phi$ & Complex STFT and its phase\\
$\bm A$ & Linear STFT magnitudes\\
$\bm D$ & Logarithmic STFT magnitudes (dB)\\
$\bm U$ & \makecell[c]{Micro-Doppler tensor of\\normalized log magnitudes}\\
$\bm I_d$ & Identity matrix of dimension $d$\\
$\bm c$ & \makecell[c]{Condition label: body part, motion,\\and observation conditions}\\
$\bm x_t$, $\bm v_t$ & Noisy sample and $v$-prediction target\\
\bottomrule
\end{tabular}%
}
\end{table}

\section{RELATED WORK}
\label{sec:related}

Radar data generation methods differ in the data they learn and the information their outputs retain.
We review human-motion sensing and data models and generative methods for radar representations.

\subsection{Human Motion Sensing and Simulation}

Micro-Doppler signatures describe frequency modulation caused by the motion of target components \cite{chen2006microdoppler,chen2019book,chen2014book}.
In human sensing, they have been used for activity recognition, gait analysis, indoor monitoring, and presence classification \cite{tahmoush2015review,kim2009svm,raj2010gait,fioranelli2015armed,seifert2019gait,nanzer2017presence,gurbuz2019spm,lekernec2019spm,amin2017indoor}.
Learning-based methods, including convolutional autoencoders and transfer learning, use labeled signatures to distinguish motion patterns \cite{seyfioglu2018cae,seyfioglu2019transfer}.
Radar systems for human sensing can provide range profiles together with micro-Doppler signatures, as demonstrated using continuous-wave and pulse-Doppler processing \cite{wang2013humanradar}.
These applications motivate data sets that cover the body motions and observation conditions relevant to the sensing task.

Human-motion simulators provide controlled radar returns with known motion and geometric parameters.
The Boulic model and subsequent radar implementations produce repeatable gait kinematics \cite{boulic1990walk,vandorp2003walk,ram2008animation}, while motion-capture and Kinect-based methods use recorded body movement \cite{erol2014kinect,erol2015kinect}.
Segmented scattering models further allow the radar contributions of individual body parts to be examined.
This paper uses the segmented pedestrian backscatter model in the MATLAB Radar Toolbox \cite{mathworks_backscatter} to obtain labeled training signals.

In the present study, simulation supplies ground truth with known body-part, motion, and observation conditions for evaluating conditional generation.

\subsection{Generative Models for Radar Representations}

The choice of a generation target determines what the model must learn and what can be reconstructed from its output.
Direct generation models complex samples, as in physics-informed diffusion for radar sea clutter \cite{li2025clutterdiffusion}.
RF-Diffusion operates on complex time--frequency coefficients of radio signals \cite{chi2024rfdiffusion}.
In radar-based human sensing, generative adversarial networks have been used to generate micro-Doppler images for activity data augmentation \cite{erol2019ganaug,alnujaim2019igarss,alnujaim2020gan}.

Diffusion models learn to reverse a prescribed noise process and can incorporate labels or continuous parameters to control generation \cite{ho2020ddpm,nichol2021improved}.
DDIM provides an implicit sampling procedure \cite{song2021ddim}, while U-Net, residual-network, and transformer architectures provide alternative denoisers \cite{ronneberger2015unet,he2016resnet,peebles2023dit}.
The conditional generation module uses a U-Net denoiser.
We compare these three denoiser architectures under the same training and evaluation protocol.

RaDiGen uses these generative tools to jointly model a tensor of micro-Doppler magnitudes, with each range bin retained as a separate channel, while evaluating magnitude generation and complex-signal reconstruction as separate tasks.

\begin{figure*}[!t]
\centering
\definecolor{radigenDiffusionHeader}{RGB}{213,232,212}
\definecolor{radigenDenoiserHeader}{RGB}{248,206,204}
\definecolor{radigenReconstructionHeader}{RGB}{255,242,204}
\setlength{\unitlength}{0.25bp}
\resizebox{0.98\textwidth}{!}{%
  \begin{picture}(2048,595)
    \put(0,0){\includegraphics[width=512bp]{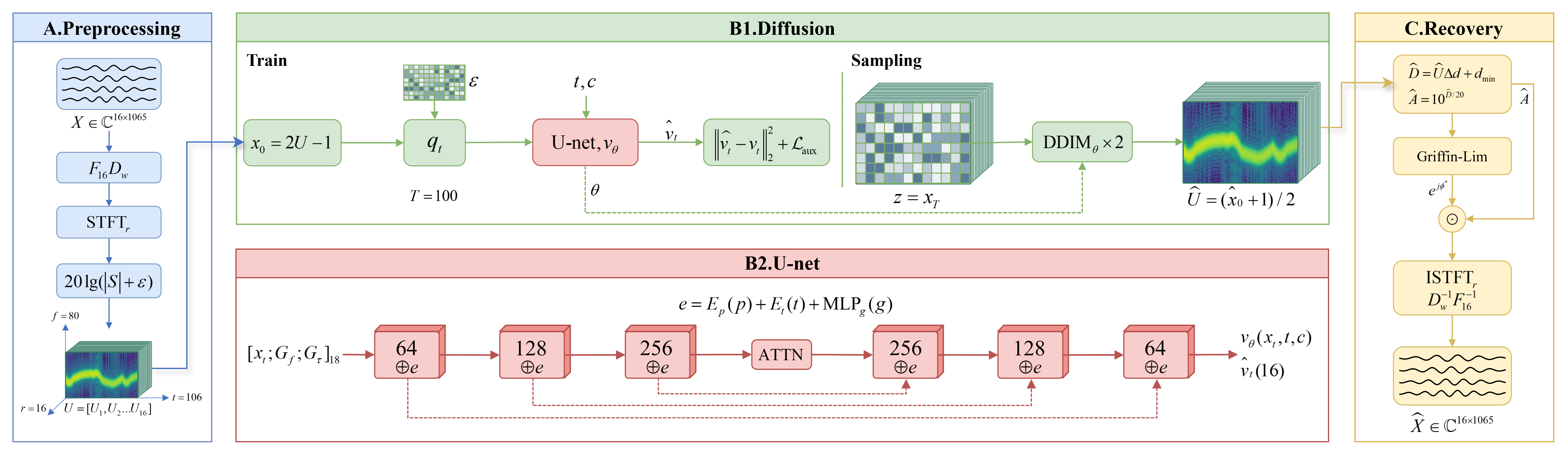}}
    \put(906,545){{\color{radigenDiffusionHeader}\rule{58bp}{7.5bp}}}
    \put(917,235){{\color{radigenDenoiserHeader}\rule{52bp}{7.5bp}}}
    \put(1811,545){{\color{radigenReconstructionHeader}\rule{47bp}{7.5bp}}}
    \put(1022,559){\makebox(0,0){\rmfamily\bfseries\fontsize{6}{7}\selectfont
      B1. Conditional Generation}}
    \put(1022,251){\makebox(0,0){\rmfamily\bfseries\fontsize{6}{7}\selectfont
      B2. U-Net Denoiser}}
    \put(1900,559){\makebox(0,0){\rmfamily\bfseries\fontsize{6}{7}\selectfont
      C. Reconstruction}}
  \end{picture}%
}
\caption{RaDiGen framework.
(A) Micro-Doppler tensor construction.
(B1) Conditional diffusion training and sampling.
(B2) U-Net denoiser.
(C) Complex radar data reconstruction with Griffin--Lim phase estimation.
Forward and inverse scaling follow \eqref{eq:normalization} and \eqref{eq:inverse_normalization}, respectively.}
\label{fig:overview}
\end{figure*}

\Needspace{10\baselineskip}
\section{\texorpdfstring{FRAMEWORK AND PROBLEM FORMULATION}{FRAMEWORK AND PROBLEM FORMULATION}}
\label{sec:model}

Fig.~\ref{fig:overview} shows the three modules of RaDiGen: preprocessing (A), conditional generation (B1 and B2), and complex echo reconstruction (C).
For training, preprocessing extracts the micro-Doppler magnitudes of individual range bins from dechirped complex echoes and stacks them in range-bin order into a multi-channel tensor.
Each tensor and its associated condition label form a training sample for the conditional generation model.
At inference, the model jointly generates all range channels from noise given a specified body part and physical conditions. 
When complex data are required, the reconstruction module converts the generated tensor to linear magnitudes, combines them with phase estimates, and applies inverse transforms to obtain a complex echo estimate in the fast-time/slow-time domain.

\Needspace{8\baselineskip}
\subsection{\texorpdfstring{Preprocessing}{Preprocessing}}

We construct the micro-Doppler tensor $\bm U$ by stacking the normalized log-magnitude STFTs of the range-bin signals as separate channels.
Each channel describes the Doppler components of one range-bin signal over slow time.
Keeping the range-bin correspondence provides the channel structure needed for joint generation and subsequent per-bin reconstruction before the inverse range transform.

Each sample contains dechirped complex FMCW radar data and the associated body-part, motion, and observation metadata.

The radar data are represented by the matrix
\begin{equation}
\bm X\in\mathbb{C}^{N_f\times N_s},
\end{equation}
where $N_f$ is the number of fast-time samples and $N_s$ is the number of slow-time pulses.
The human motion data are obtained using the segmented pedestrian backscatter model \cite{mathworks_backscatter,richards2014radar,stove1992fmcw}.

Let $\bm D_w=\operatorname{diag}(\bm w)$ contain an $N_f$-point Hamming window and let $\bm F_{N_f}$ be the $N_f$-point discrete Fourier transform (DFT) matrix.
The fast-time transform gives a slow-time signal at each range bin,
\begin{equation}
\bm Y=\bm F_{N_f}\bm D_w\bm X
      \in\mathbb{C}^{N_f\times N_s}.
\label{eq:rangefft}
\end{equation}

For the $r$th range bin, the STFT is
\begin{equation}
S_r(m,n)=
\sum_{\ell}Y_r(\ell)g(\ell-nH)
\exp\left(-j\frac{2\pi m\ell}{N_{\mathrm{FFT}}}\right),
\label{eq:stft}
\end{equation}
where $g$ is a Kaiser window of length $M$, $H$ is the hop size, and $N_{\mathrm{FFT}}$ is the transform length.
Stacking the STFTs gives $\bm S\in\mathbb{C}^{N_f\times N_{\mathrm{FFT}}\times N_{\mathrm{frm}}}$, where $N_{\mathrm{frm}}$ is the number of slow-time frames.

An element of $\bm A=|\bm S|$ is the spectral magnitude at a given range bin, Doppler bin, and slow-time frame.
We then define the logarithmic magnitude as
\begin{equation}
\bm D=20\log_{10}(\bm A+\epsilon_{\mathrm{num}}).
\end{equation}
Here, $\epsilon_{\mathrm{num}}$ is machine epsilon, distinct from the diffusion noise $\bm\epsilon$.
Global percentile limits $d_{\min}$ and $d_{\max}$ set a common scale for the micro-Doppler tensor,
\begin{equation}
\begin{aligned}
\bm U&=\operatorname{clip}\left(
\frac{\bm D-d_{\min}}{d_{\max}-d_{\min}},0,1\right),\\
\bm U&\in[0,1]^{N_f\times N_{\mathrm{FFT}}\times N_{\mathrm{frm}}}.
\end{aligned}
\label{eq:normalization}
\end{equation}
A common pair of limits is used across samples and range channels within each dataset; Section~\ref{sec:setup} gives the normalization limits for the base dataset.
This preserves a common magnitude scale for comparing channels, while percentile clipping remains irreversible.
Although the range dimension retains the structure needed for inverse range processing, phase loss and clipping limit recovery of the original complex echo.

\Needspace{7\baselineskip}
\subsection{\texorpdfstring{Conditional Generation}{Conditional Generation}}
\label{sec:gen_task}

Given a body part and physical conditions encoded by $\bm c$, RaDiGen models the conditional distribution $p_\theta(\bm U\mathord{|}\bm c)$ of the complete micro-Doppler tensor.
We denote a sample drawn from this distribution by $\widehat{\bm U}$.

The condition label paired with each training tensor is defined for the two datasets as follows:
\begin{equation}
\begin{aligned}
\bm c&=(p,\bm g),\\
\bm g_{\mathrm{base}}&=(x_{\mathrm{init}},R_{\mathrm{init}},h,\psi),\\
\bm g_{\mathrm{ext}}&=(h,v,R_{\mathrm{init}},\theta,h_{\mathrm{rad}}).
\end{aligned}
\label{eq:condition}
\end{equation}
Here, $p$ is body part, $x_{\mathrm{init}}$ is the initial $x$ coordinate, $R_{\mathrm{init}}$ is the initial radar-to-target reference-point range, $h$ is body height, and $\psi$ is heading.
The condition label for the extended dataset explicitly supplies walking speed $v$, aspect angle $\theta$, and radar height $h_{\mathrm{rad}}$.
Heading and aspect angle describe different quantities and are not used interchangeably.
Heading specifies the direction of motion in the scene coordinate system, whereas aspect angle describes the target orientation relative to the radar line of sight.
Only the base dataset binds walking speed to height, as specified in Section~\ref{sec:setup}.

\Needspace{6\baselineskip}
\subsection{\texorpdfstring{Complex Echo Reconstruction}{Complex Echo Reconstruction}}
\label{sec:recon_task}

We first convert the generated tensor $\widehat{\bm U}$ to linear STFT magnitudes.
We estimate the phase in each range bin and combine it with the corresponding magnitudes to form complex STFT coefficients.
In controlled experiments, we use the reference phase to isolate the effect of magnitude errors.
We then apply the inverse transforms to estimate the complex echo $\widehat{\bm X}$.
Section~\ref{sec:recover} defines the inverse processing steps and examines the information required for recovery.

Generation fidelity and complex data reconstruction are evaluated separately using the protocol in Section~\ref{sec:setup}.

\Needspace{8\baselineskip}
\section{\texorpdfstring{MULTI-CHANNEL CONDITIONAL DIFFUSION}{MULTI-CHANNEL CONDITIONAL DIFFUSION}}
\label{sec:diffusion}

This section presents the conditional generation module of RaDiGen for the task formulated in Section~\ref{sec:model}-\ref{sec:gen_task}.
The range bins retained by preprocessing form the channel dimension of the micro-Doppler tensor. 
The diffusion model treats the complete tensor as one sample, and a single U-Net predicts the denoising targets for all channels jointly under the same condition label.
Fig.~\ref{fig:overview}(B1) shows diffusion training and sampling, and Fig.~\ref{fig:overview}(B2) details the U-Net denoiser.
Algorithm~\ref{alg:radigen} summarizes training and sampling for the diffusion model.

\begin{algorithm}[!t]
\caption{Training and Sampling for Multi-Channel Conditional Diffusion}
\label{alg:radigen}
\begin{algorithmic}[1]
\REQUIRE micro-Doppler tensors $\bm U$
\REQUIRE condition labels $\bm c$
\REQUIRE diffusion length $T=100$
\STATE \textbf{Training}
\FOR{each iteration}
  \STATE map $\bm U$ from $[0,1]$ to $\bm x_0\in[-1,1]$
  \STATE draw $t\in\{1,\ldots,T\}$ and
  $\bm\epsilon\sim\mathcal{N}(0,\bm I_d)$
  \STATE set $\bm x_t=\sqrt{\bar{\alpha}_t}\bm x_0+\sqrt{1-\bar{\alpha}_t}\bm\epsilon$
  \STATE form the $v$-prediction target $\bm v_t$ and minimize \eqref{eq:loss}
\ENDFOR
\STATE keep the weights with the highest validation SSIM
\STATE \textbf{Sampling}
\STATE draw $\bm x\sim\mathcal{N}(0,\bm I_d)$
\STATE obtain $\widehat{\bm x}_0$ by two-step DDIM with $\bm c$, $\eta=0$
\STATE map $\widehat{\bm x}_0$ to $\widehat{\bm U}=(\widehat{\bm x}_0+1)/2$
\STATE return $\widehat{\bm U}$
\end{algorithmic}
\end{algorithm}

\subsection{Forward Diffusion}

Before diffusion, the micro-Doppler tensor $\bm U$ is linearly mapped from $[0,1]$ to $[-1,1]$ to obtain $\bm x_0$.
The forward process is
\begin{equation}
q(\bm x_t\mid\bm x_0)=
\mathcal{N}\left(
\sqrt{\bar{\alpha}_t}\bm x_0,
(1-\bar{\alpha}_t)\bm I_d\right),
\label{eq:forwarddiffusion}
\end{equation}
where $\bm I_d$ is the identity matrix with $d$ equal to the number of elements in the micro-Doppler tensor, $t\in\{1,\ldots,T\}$, $T=100$, and $\bar{\alpha}_t$ follows a cosine schedule \cite{nichol2021improved}.
With $\bm\epsilon\sim\mathcal N(\bm 0,\bm I_d)$, the $v$-prediction target is \cite{salimans2022progressive},
\begin{equation}
\bm v_t=
\sqrt{\bar{\alpha}_t}\bm\epsilon
-\sqrt{1-\bar{\alpha}_t}\bm x_0,
\end{equation}
The denoiser predicts this target as $\bm v_\theta(\bm x_t,t,\bm c)$.

\subsection{U-Net Denoiser}

The noisy micro-Doppler tensor batch has shape $[B,16,80,106]$, where $B$ is the batch size.
Each sample contains 16 Doppler--slow-time spectrograms, one per range bin.
Doppler and padded slow-time coordinates, each mapped linearly to $[-1,1]$, are concatenated as two additional input channels.
At each diffusion step, the U-Net jointly predicts $\bm v_t$ for all 16 range bins.
The generated micro-Doppler tensor is obtained through subsequent sampling.

All range channels of a sample share one condition label.
The denoiser combines a categorical body-part embedding, an encoding of the continuous physical conditions, and an embedding of diffusion time.
The body-part entry specifies P1 (left foot), P4 (right forearm), or P6 (head).
For the base dataset, $(x_{\mathrm{init}},R_{\mathrm{init}},h,\psi)$ are centered at $(32,20.5,1.6,0)$ and scaled by $(4,4,0.2,180)$ before the multilayer perceptron.
The condition label for the extended dataset explicitly includes walking speed and radar height in $\bm g_{\mathrm{ext}}$.
The resulting condition embedding and the diffusion-time embedding are added and injected into each residual block to guide the complete tensor.

The U-Net architecture \cite{ronneberger2015unet} uses channel widths 64, 128, and 256, with self-attention in the 256-channel encoder and decoder stages and in the bottleneck.
The slow-time width is reflection-padded from 106 to 112 before three downsampling operations and cropped after the output layer.
Residual-block dropout is 0.1.

\subsection{Training and Sampling}

The training objective combines $v$-prediction error with three penalties on the estimated clean micro-Doppler tensor.
The diffusion objective is
\begin{equation}
\mathcal{L}_{v}=
\E_{t,\bm x_0,\bm\epsilon}
\left[
\left\|
\bm v_t-\bm v_\theta(\bm x_t,t,\bm c)
\right\|_2^2
\right].
\end{equation}
The predicted clean sample is
\begin{equation}
\widehat{\bm x}_0=
\sqrt{\bar{\alpha}_t}\bm x_t-
\sqrt{1-\bar{\alpha}_t}\bm v_\theta(\bm x_t,t,\bm c).
\end{equation}
Auxiliary losses are calculated after mapping $\widehat{\bm x}_0$ back to the micro-Doppler tensor domain:
\begin{equation}
\mathcal{L}=\mathcal{L}_{v}
+\lambda_1\mathcal{L}_{1}
+\lambda_s\mathcal{L}_{\mathrm{SSIM}}
+\lambda_g\mathcal{L}_{\mathrm{grad}},
\label{eq:loss}
\end{equation}
where $(\lambda_1,\lambda_s,\lambda_g)=(0.05,0.05,0.025)$.
Here, $\mathcal{L}_1$ is the mean absolute error, $\mathcal{L}_{\mathrm{SSIM}}=1-\mathrm{SSIM}$ uses a $7\times7$ uniform local window during training, and $\mathcal{L}_{\mathrm{grad}}$ is the mean absolute error between first differences along the Doppler and slow-time axes.

Inference for the base dataset uses two-step DDIM sampling with $\eta=0$ \cite{song2021ddim}.
The condition-dropout probability is zero, and sampling uses conditional predictions without classifier-free guidance.
The final clean sample is mapped from $[-1,1]$ to $[0,1]$, as summarized in Algorithm~\ref{alg:radigen}.

\section{\texorpdfstring{PHASE RETRIEVAL AND INVERSE TRANSFORMS}{PHASE RETRIEVAL AND INVERSE TRANSFORMS}}
\label{sec:recover}

The reconstruction module addresses the task formulated in Section~\ref{sec:model}-\ref{sec:recon_task}.
The generated micro-Doppler tensor $\widehat{\bm U}$ retains the range-bin correspondence established by preprocessing, allowing a complex STFT to be constructed for each bin and inverted to obtain a complex echo estimate $\widehat{\bm X}$ in the original sampling domain. 
This requires phase information in addition to the generated magnitudes.
We first specify the inverse processing steps and then analyze the phase ambiguity that limits recovery.

\Needspace{8\baselineskip}
\subsection{Inverse Signal Chain}

The inverse chain first converts the generated micro-Doppler tensor $\widehat{\bm U}$ to linear STFT magnitudes,
\begin{equation}
\begin{aligned}
\widehat{\bm D}&=
\widehat{\bm U}(d_{\max}-d_{\min})+d_{\min},\\
\widehat{\bm A}&=\max\left(10^{\widehat{\bm D}/20}-\epsilon_{\mathrm{num}},0\right).
\end{aligned}
\label{eq:inverse_normalization}
\end{equation}
Inverse scaling maps entries clipped in \eqref{eq:normalization} to the corresponding percentile limits; it does not recover the values removed by clipping.

The linear magnitudes and the estimated or supplied phase $\widehat{\bm\Phi}$ form the complex STFT estimate
\begin{equation}
\widehat{\bm S}
=\widehat{\bm A}\odot\exp(j\widehat{\bm\Phi}).
\end{equation}

We apply Griffin--Lim \cite{griffin1984signal} independently to each range bin, alternating inverse and forward STFTs and imposing the prescribed magnitude at each iteration. 
In controlled experiments, we use phase from the corresponding reference STFT to examine how magnitude errors affect the reconstructed echo.

An inverse STFT (ISTFT) in each range bin gives $\widehat{\bm Y}$, and the inverse range transform gives
\begin{equation}
\widehat{\bm X}
=\mathcal{C}_{N_s}\left(
\bm D_w^{-1}\bm F_{N_f}^{-1}\widehat{\bm Y}\right),
\label{eq:inverse_range}
\end{equation}
Here, $\mathcal{C}_{N_s}$ crops the padded slow-time dimension to its original length $N_s$.
The Hamming window has nonzero coefficients, so its diagonal matrix is invertible.
A generated magnitude and a supplied phase may form an inconsistent STFT, in which case the inverse chain yields a time-domain estimate whose STFT may differ from the prescribed coefficients.

\subsection{Phase Ambiguity}

Let $\mathcal M$ denote the forward transform, magnitude extraction, and normalization.
Consistency with the generated representation requires $\mathcal M(\widehat{\bm X})\approx\widehat{\bm U}$, whereas reference-signal agreement compares $\widehat{\bm X}$ with the corresponding $\bm X$ after alignment by one global phase.
These criteria are distinct because the micro-Doppler tensor does not determine the relative phases between range-bin signals.
In Section~\ref{sec:setup}-\ref{sec:evaluation}, we assess magnitude consistency before normalization using the input-magnitude error in the linear STFT domain, and reference-signal agreement using the globally phase-aligned complex relative error.

Under suitable conditions on the window, overlap, and signal support, the STFT magnitudes of a single signal determine it up to a constant phase factor \cite{jaganathan2016stft}.
When range bins are processed independently, this factor can differ across bins.

Let
\begin{equation}
\bm P_{\bm\phi}=
\operatorname{diag}
\left(e^{j\phi_1},\ldots,e^{j\phi_{N_f}}\right)
\end{equation}
for an arbitrary set of phases $\bm\phi$, and define $\bm Y_{\bm\phi}=\bm P_{\bm\phi}\bm Y$.
By STFT linearity,
\begin{equation}
\left|\STFT(Y_{\bm\phi,r})\right|
=
\left|e^{j\phi_r}\STFT(Y_r)\right|
=
\left|\STFT(Y_r)\right|
\label{eq:phase_invariance}
\end{equation}
for every range bin $r$.
All $\bm Y_{\bm\phi}$ therefore produce the same STFT magnitudes.
The corresponding complex signals in the original sampling domain are
\begin{equation}
\bm X_{\bm\phi}
=\bm D_w^{-1}\bm F_{N_f}^{-1}
\bm P_{\bm\phi}\bm F_{N_f}\bm D_w\bm X.
\label{eq:echo_family}
\end{equation}
Applying different phase factors to two nonzero range-bin signals produces a different relative phase between those bins.
Since the range transform is invertible, the resulting complex signals cannot be aligned by a single global phase.
Thus, magnitude-only recovery is nonunique without additional constraints on the phases across bins.

Applied separately to each range bin, Griffin--Lim supplies no constraint on the relative phases in \eqref{eq:echo_family}.
The ambiguity also persists after normalization and clipping because identical STFT magnitudes yield identical micro-Doppler tensors.

\section{EXPERIMENTAL SETUP}
\label{sec:setup}

We use two datasets in our experiments. In the base dataset, walking speed is tied to body height, and the target heading and radar position are fixed. In the extended dataset, body height, walking speed, initial range, aspect angle, and radar height can vary independently. On the base dataset, we compare RaDiGen with direct generation in the same micro-Doppler representation and assess how accurately RaDiGen reproduces linear STFT magnitudes and the distribution of energy across range bins. We also evaluate complex echo reconstruction by varying the sources of magnitude and phase. On the extended dataset, we train RaDiGen separately and evaluate it on held-out scenes in two tests, one without parameter interpolation and one with single-parameter interpolation.

\subsection{Simulation and Data Splits}

Each simulated scene contains three labeled body-part samples under shared motion and observation conditions.
Both evaluations split complete scenes so that their three body-part samples remain in the same subset.

The base dataset is generated with the source model in Section~\ref{sec:model} and a fixed 24-GHz FMCW radar.
The radar is located at $[25,25,0]$ m, with bandwidth 30 MHz and fast-time sampling rate 60 MHz.
The range resolution is
\begin{equation}
\Delta R=\frac{c}{2B}=5~\mathrm{m}.
\end{equation}
The initial human position is sampled with $x\in[28,36]$ m and $y\in[3,9]$ m.
The three body segments are P1 (left foot), P4 (right forearm), and P6 (head).

The heights are 1.6, 1.7, and 1.8~m, with heading fixed at $\psi=0^\circ$.
Each height is paired with a walking speed according to $v=0.5h\times1.4$, with $h$ in meters and $v$ in meters per second.
The corresponding speeds are 1.12, 1.19, and 1.26~m/s, respectively.

The base dataset contains 300 simulated scenes, giving 900 body-part samples.
The training, validation, and test subsets contain 240, 30, and 30 scenes, respectively, corresponding to 720, 90, and 90 samples.
Table~\ref{tab:data} summarizes the data and representation parameters.
For the STFT, the slow-time sequence is zero-padded from 1065 to 1070 samples, yielding 106 frames with the selected window and hop size.

The base dataset's magnitude scale is estimated independently of these splits.
The 1st and 99.5th percentiles of 300 separate normalization scenes give $d_{\min}=-177.6125$~dB and $d_{\max}=-71.2175$~dB for \eqref{eq:normalization}.
These scenes are used only to estimate the normalization limits, not as part of the 300 training, validation, and test scenes.

\begin{table}[!t]
\caption{Radar, Representation, and Data Parameters for the Base Dataset}
\label{tab:data}
\centering
\tablefont
\begin{tabular}{@{}cc@{}}
\toprule
Parameter & Value\\
\midrule
Carrier frequency & 24 GHz\\
Bandwidth / sampling rate & 30 / 60 MHz\\
Radar position & $[25,25,0]$ m\\
Fast-time / slow-time size & $N_f=16$, $N_s=1065$\\
Human height & 1.6, 1.7, 1.8 m\\
Corresponding walking speed & 1.12, 1.19, 1.26 m/s\\
Heading & $0^\circ$\\
STFT window & Kaiser, $M=20$, $\beta=6$\\
STFT overlap / FFT length & 10 / 80\\
Micro-Doppler tensor size & $16\times80\times106$\\
Normalization scenes & 300 (separate set)\\
Scenes & 300 (240/30/30)\\
Body-part samples & 900 (720/90/90)\\
\bottomrule
\end{tabular}
\end{table}

The extended dataset separates motion and observation variables that are coupled or fixed in the base dataset.
The model is conditioned on body part and five physical variables: body height, walking speed, initial range, aspect angle, and radar height.
We evaluate RaDiGen on held-out scenes from the extended dataset under two settings.
The test without parameter interpolation contains 250 scenes in which each of the five physical parameters takes a value observed during training.
The single-parameter interpolation test comprises five groups of 60 scenes each.
In each group, one parameter takes a previously unseen value within its training range, while the other four take values observed during training.
Here, \emph{interpolation} means generation at such unseen interior parameter values; it does not denote an interpolation algorithm applied to stored samples.

\subsection{Training Configuration}

RaDiGen trained on the base dataset and its comparison models use a common training and evaluation protocol.
RaDiGen generates the complete micro-Doppler tensor.
The direct generation baseline uses a conditional diffusion model with a two-channel U-Net to generate the real and imaginary parts of the dechirped complex radar echo.
Both generation routes use the same data split, 50,000 training iterations, a batch size of 8, and two-step DDIM sampling for validation and test evaluation.
The RaDiGen U-Net results come from a single training run; the overall generation metrics and the U-Net backbone metrics use the same 90 test samples and checkpoint.
AdamW uses $\beta_1=0.9$, $\beta_2=0.999$, weight decay $10^{-4}$, an initial learning rate of $2\times10^{-4}$, a 1000-iteration warmup, and cosine decay to $2\times10^{-5}$.
An exponential moving average with decay 0.999 tracks the weights, and the checkpoint with the highest validation SSIM is retained.
The direct generation checkpoint is selected by validation SSIM after its outputs have been converted to micro-Doppler tensors.

The backbone comparison replaces the U-Net with similarly sized ResNet \cite{he2016resnet} and DiT \cite{peebles2023dit} denoisers while keeping the split, labels, loss, optimization, validation selection, hardware, and sampler fixed.

Training uses full precision on one NVIDIA GeForce RTX 3090 GPU with 24 GB of memory.
The training run, including validation every 2,000 iterations, took 50.6 minutes.
The host provides 15 virtual CPU cores from an Intel Xeon Platinum 8358P processor and 90 GB of memory.
The implementation uses PyTorch 2.5.1 and CUDA 12.4.

The extended evaluation uses RaDiGen trained on the extended dataset and its validation-selected checkpoint at 248,000 steps for every test group.
Consequently, differences between scores on the base and extended datasets reflect different data and model configurations and are not a controlled before-and-after comparison.

\subsection{Evaluation Protocol and Baselines}
\label{sec:evaluation}

RaDiGen directly outputs normalized micro-Doppler tensors.
For direct generation, we obtain the same representation by applying the range processing, STFT, and normalization used for the ground truth.
For a generated tensor $\widehat{\bm U}$ and its ground truth $\bm U$, the sample MSE is
\begin{equation}
\operatorname{MSE}(\widehat{\bm U},\bm U)
=\frac{\sum_{r,m,n}(\widehat U_{r,m,n}-U_{r,m,n})^2}{N_f N_{\mathrm{FFT}} N_{\mathrm{frm}}}.
\label{eq:eval_mse}
\end{equation}
For local windows $x$ and $y$ at corresponding positions in the generated and ground-truth range-bin spectrograms, the SSIM score is \cite{wang2004ssim}
\begin{equation}
SSIM(x,y)=\frac{(2\mu_x\mu_y+C_1)(2\sigma_{xy}+C_2)}{(\mu_x^2+\mu_y^2+C_1)(\sigma_x^2+\sigma_y^2+C_2)}.
\label{eq:eval_ssim}
\end{equation}
The local means, variances, and covariance use Gaussian weights with standard deviation $1.5$.
For the data range $[0,1]$, $C_1=\textcolor{black}{(0.01)^2}$ and $C_2=\textcolor{black}{(0.03)^2}$.
We average local SSIM scores within each spectrogram and then across all 16 range bins.
On normalized tensors, we also report PSNR, Pearson correlation after flattening, and relative $\ell_2$ error.

After inverse scaling, we evaluate linear STFT magnitudes using relative $\ell_2$ error and Pearson correlation.
The error is normalized by the original reference magnitude norm, and the correlation is computed on flattened magnitudes.
We report MAE and RMSE in dB.
Base test-set metrics are computed per sample and averaged over 90 samples.
Each bin's energy fraction is the sum of its squared linear magnitudes over Doppler and time divided by the corresponding sum over all bins.
The energy-fraction $\ell_1$ error is the $\ell_1$ distance between the generated and reference fraction vectors.

On the extended dataset, SSIM and energy-fraction $\ell_1$ error use all 16 bins.
Active-bin magnitude error is the relative $\ell_2$ error computed jointly over bins containing at least 1\% of the reference energy.
For each metric, we score each draw separately, average the three draws per body part, and then average the three body parts per scene.
Group means weight all scenes equally.

Training-sample retrieval selects one training tensor of the same body part by Euclidean distance between standardized physical conditions.
For single-parameter interpolation, the other four parameters must match.
Retrieval uses the same scene-level aggregation without averaging multiple draws.
Representative extended scenes are selected near their group's median scene-level SSIM.

With reference phase fixed, the original reference magnitude provides the inversion baseline.
For phase estimation, we apply 32 Griffin--Lim iterations independently to each bin from zero initial phase, using either original reference or generated magnitudes.
Complex echo relative $\ell_2$ error uses the reference echo norm and one optimal global phase alignment over the entire echo, without amplitude rescaling.
Input-magnitude error compares the reconstructed echo's linear STFT magnitude with the supplied magnitude using relative $\ell_2$ error normalized by the supplied magnitude norm.

\section{RESULTS AND DISCUSSION}
\label{sec:results}

Following the experimental setup in Section~\ref{sec:setup}, we report results on the base and extended datasets.
We first use the base dataset to evaluate micro-Doppler generation quality and range-bin energy allocation (Sections~\ref{sec:results}-\ref{sec:generation_quality} and~\ref{sec:results}-\ref{sec:magnitude_fidelity}).
On the extended dataset, we examine generalization across physical conditions using held-out scenes with and without parameter interpolation (Section~\ref{sec:results}-\ref{sec:extended}).
We then return to the base dataset to assess how the sources of magnitude and phase affect complex echo reconstruction (Section~\ref{sec:results}-\ref{sec:reconstruction_results}).
Section~\ref{sec:results}-\ref{sec:limitations} discusses the limitations.

\subsection{Micro-Doppler Generation Quality}
\label{sec:generation_quality}

\begin{figure}[t]
\centering
\includegraphics[width=\columnwidth]{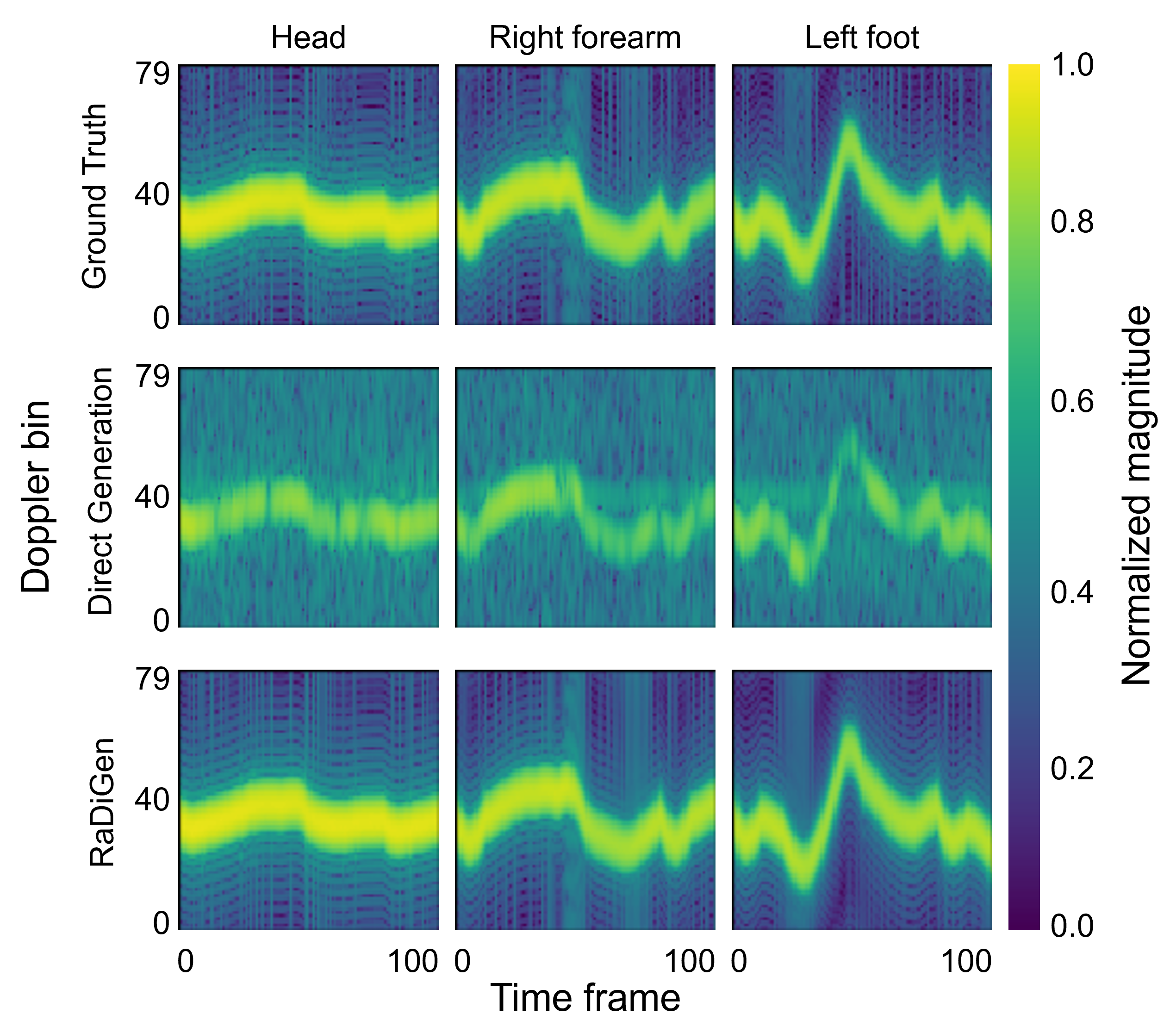}
\par\vspace{-3pt}
\caption{Micro-Doppler spectrograms for three samples from the base test set.
Each column shows the same sample and range bin for the ground truth, direct generation, and RaDiGen, from top to bottom.
All panels share a normalized magnitude scale.}
\label{fig:qualitative}
\end{figure}

\begin{figure}[!t]
\centering
\includegraphics[width=\columnwidth]{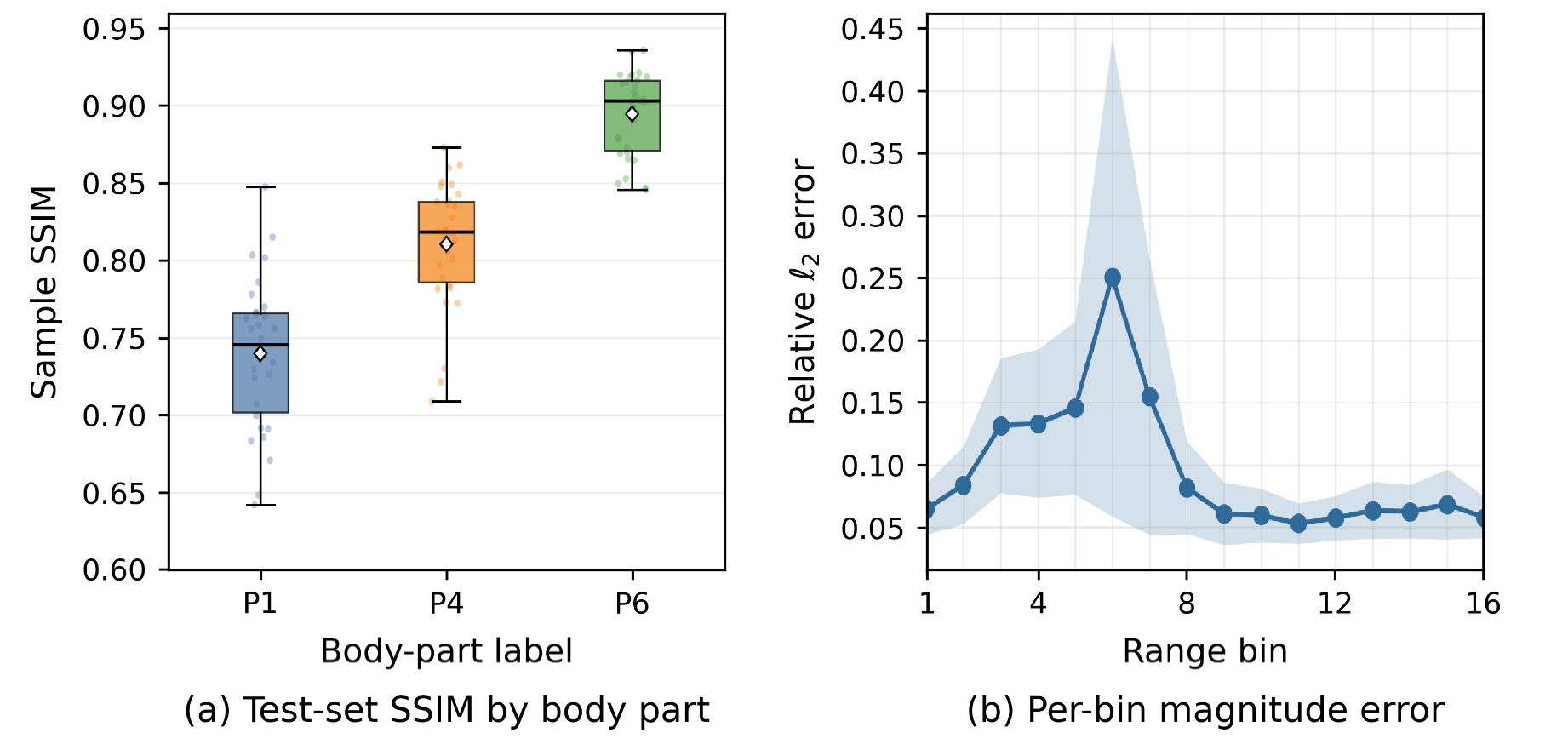}
\par\vspace{-3pt}
\caption{Fidelity on the test set of the base dataset.
(a) Sample SSIM for P1, P4, and P6: boxes show the IQR, lines the median, whiskers 1.5 IQR, dots samples, and diamonds the mean.
(b) Per-bin linear-magnitude relative $\ell_2$ error: mean and one sample standard deviation over 90 samples.}
\label{fig:quantitative}
\end{figure}

On the test set of the base dataset, RaDiGen achieves a mean SSIM of $0.8149$, compared with $0.3005$ for direct generation (Table~\ref{tab:direct_vs_intermediate}).
RaDiGen also has a lower relative $\ell_2$ error in linear STFT magnitude ($0.0935$ versus $0.7689$).
Under these settings, generating micro-Doppler tensors yields higher spectral fidelity than direct generation. The experiment does not quantify computational or sample complexity.

\begin{table}[!t]
\caption{Generation Quality on the Base Test Set}
\label{tab:direct_vs_intermediate}
\centering
\tablefont
\setlength{\tabcolsep}{3pt}
\begin{tabular}{@{}ccc@{}}
\toprule
Method & SSIM & \makecell[c]{Relative $\ell_2$ error\\in linear magnitude}\\
\midrule
{Direct generation} & 0.3005 & 0.7689\\
RaDiGen & \textbf{0.8149} & \textbf{0.0935}\\
\bottomrule
\end{tabular}
\end{table}

\begin{table}[!t]
\caption{Mean Generation Metrics on the Base Test Set}
\label{tab:generation}
\centering
\tablefont
\setlength{\tabcolsep}{3pt}
\begin{tabular}{@{}ccccc@{}}
\toprule
Category & $n$ & SSIM & Corr & MSE ($\times 10^{-3}$)\\
\midrule
Overall & 90 & 0.8149 & 0.9826 & 1.858\\
P1 & 30 & 0.7397 & 0.9770 & 2.474\\
P4 & 30 & 0.8104 & 0.9811 & 1.914\\
P6 & 30 & \textbf{0.8946} & \textbf{0.9897} & \textbf{1.185}\\
\bottomrule
\end{tabular}\par
\smallskip
\end{table}

The visual differences between the generation routes include ridge contrast and background structure, in addition to the main trajectory.
In Fig.~\ref{fig:qualitative}, direct generation follows much of the ridge motion but produces lower contrast and stronger vertical background artifacts.
RaDiGen more closely reproduces the reference contrast and weaker structured patterns in these examples.

Full test-set statistics show how generation quality varies across body parts.
Table~\ref{tab:generation} reports the overall and body-part-level SSIM, correlation, and MSE; mean PSNR and relative $\ell_2$ error in the normalized tensor are $27.7259$~dB and $0.0950$.
Fig.~\ref{fig:quantitative}(a) shows lower SSIM for the left foot and higher SSIM for the head, consistent with the body-part means in Table~\ref{tab:generation}.
The faster-varying foot trajectories are consistent with this quality gap, although the experiment does not isolate motion complexity as its cause.

The U-Net achieves the highest fidelity among the three denoisers under the reported settings.
Table~\ref{tab:backbones} shows higher SSIM and correlation and lower MSE than the similarly sized ResNet and DiT models.
This comparison supports the U-Net choice for the present representation and training protocol.

\begin{table}[!t]
\caption{Diffusion Backbone Comparison on the Base Test Set}
\label{tab:backbones}
\centering
\tablefont
\setlength{\tabcolsep}{4pt}
\begin{tabular}{@{}cccc@{}}
\toprule
Backbone & SSIM & Corr & MSE ($\times 10^{-3}$)\\
\midrule
ResNet & 0.6206 & 0.9689 & 3.483\\
DiT & 0.5435 & 0.9615 & 4.239\\
U-Net & \textbf{0.8149} & \textbf{0.9826} & \textbf{1.858}\\
\bottomrule
\end{tabular}
\end{table}

\subsection{\texorpdfstring{Magnitude and Range-Channel Energy Fidelity}{Magnitude and Range-Channel Energy Fidelity}}
\label{sec:magnitude_fidelity}

\begin{figure*}[t]
\centering
\includegraphics[width=0.95\textwidth]{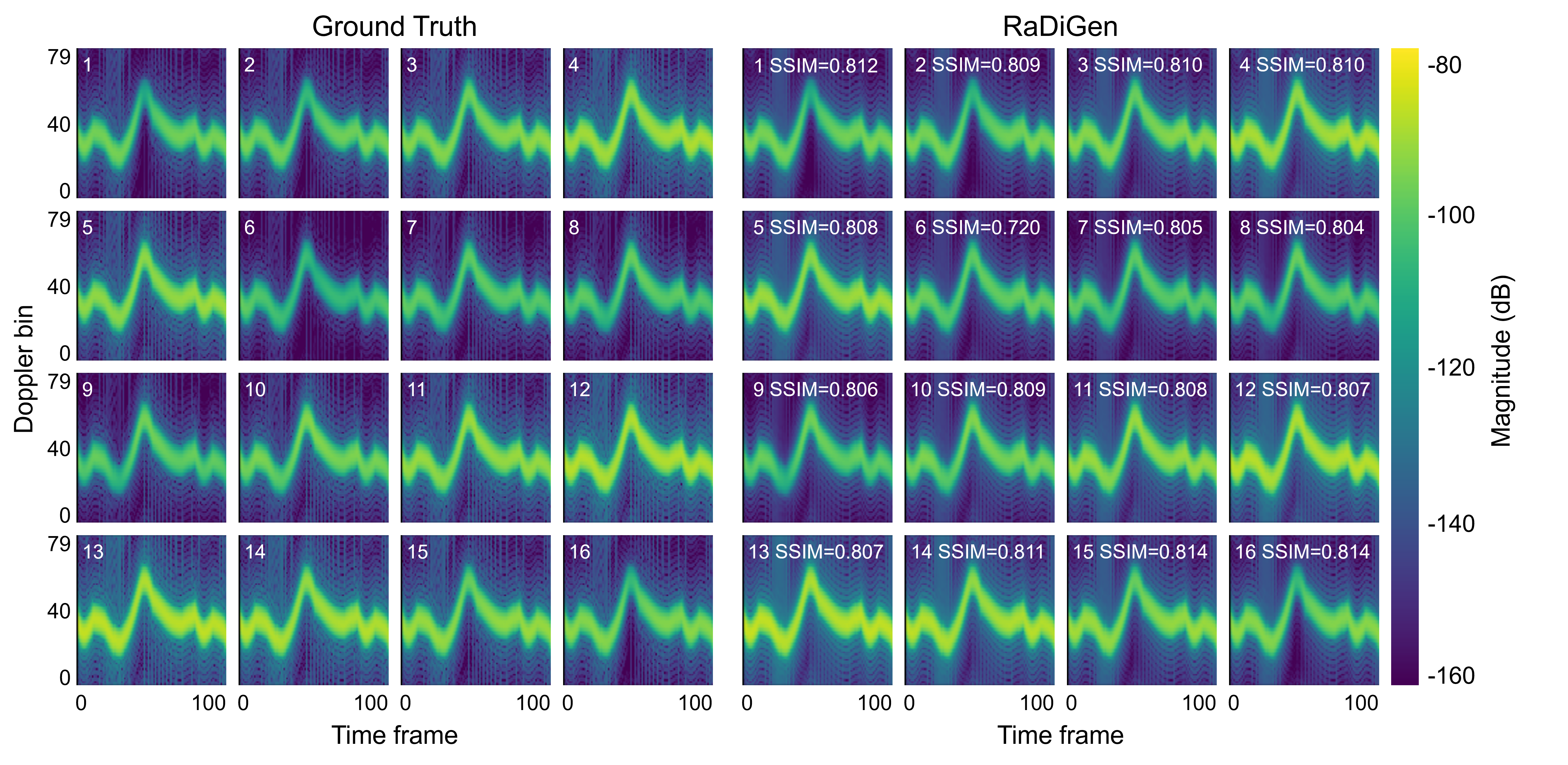}
\caption{Left-foot spectrograms across all 16 range bins.
The ground-truth (left) and RaDiGen (right) grids share a dB scale, with bins numbered 1--16 from left to right, row by row.
Each SSIM compares the generated spectrogram with the ground truth for the same bin.}
\label{fig:magnitude}
\end{figure*}

\begin{figure}[!t]
\centering
\includegraphics[width=0.85\columnwidth]{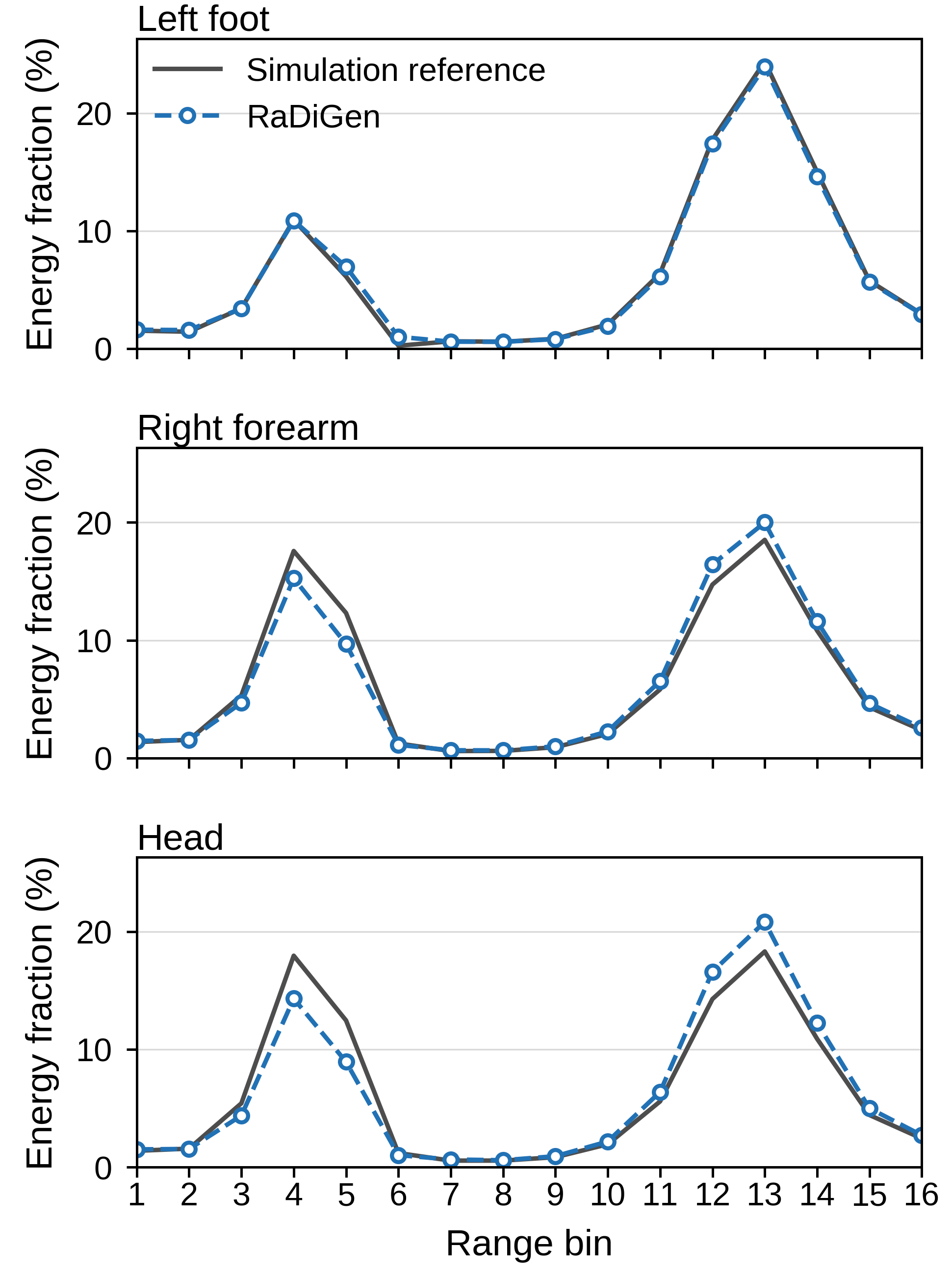}
\caption{Range-bin energy fractions for the left foot (P1), right forearm (P4), and head (P6) in the same scene.
Solid gray and dashed blue curves show the ground truth and RaDiGen, respectively.}
\label{fig:range_energy}
\end{figure}

\begin{table}[!t]
\caption{Mean STFT Magnitude Fidelity on the Base Test Set}
\label{tab:magnitude}
\centering
\tablefont
\setlength{\tabcolsep}{3pt}
\begin{tabular}{@{}ccc@{}}
\toprule
Comparison & dB-RMSE & Corr\\
\midrule
\makecell[c]{Generated vs. clipped reference} & 4.4814 & 0.9962\\
\makecell[c]{Generated vs. original STFT} & 4.6690 & 0.9962\\
\makecell[c]{Clipped reference vs. original STFT} & \textbf{0.8997} & \textbf{0.9999}\\
\bottomrule
\end{tabular}\par
\smallskip
{\footnotesize Clipping serves as a preprocessing control.
Corr is the mean per-sample Pearson correlation of flattened linear STFT magnitudes.
Boldface marks the best value in each column.}\par
\end{table}
\setlength{\textfloatsep}{14pt} 

We examine the generated magnitudes across all 16 range bins (Fig.~\ref{fig:magnitude}) and the corresponding energy fractions (Fig.~\ref{fig:range_energy}).
Against the original STFT magnitude, RaDiGen achieves correlation $0.9962$ and mean relative $\ell_2$ error $0.0935$; its dB-domain MAE and RMSE are $2.8234$ and $4.6690$~dB.
Table~\ref{tab:magnitude} reports dB-RMSE and correlation for the generated magnitudes and the clipping-only control, whose dB-RMSE is $0.8997$~dB.
The high correlation accompanies a nonzero magnitude error and therefore does not establish exact magnitude recovery.

Per-bin errors reveal variation hidden by the overall magnitude error.
Fig.~\ref{fig:quantitative}(b) shows a larger mean and spread around bin~6 than around bins~12--14.
Because a small reference magnitude can produce a large relative error, the per-bin curve is read together with energy fractions rather than as an energy-weighted error.

Energy-fraction profiles check whether the generated magnitudes preserve allocation across the complete range-channel dimension.
Fig.~\ref{fig:range_energy} compares P1, P4, and P6 from a scene with shared body and radar geometry.
The generated left-foot profile closely follows both peaks, while the forearm and head profiles retain the main peaks but exhibit larger deviations in energy allocation.
Across the test set of the base dataset, the mean energy-fraction $\ell_1$ error is $0.0737$.

The complete 16-bin spectrogram comparison exposes channel-dependent brightness and contrast that a single-bin example cannot show.
In Fig.~\ref{fig:magnitude}, corresponding positions in the two grids represent the same bin and share one dB scale.
RaDiGen broadly retains the strong and weak channel pattern and the main ridge trajectory, while its background textures are smoother than the reference.
The common scale makes these brightness differences interpretable alongside the energy fractions in Fig.~\ref{fig:range_energy}.
For this left-foot example, the all-channel linear-magnitude relative error and correlation are $0.0906$ and $0.9963$; these scores describe the complete sample, not a single panel.

\subsection{\texorpdfstring{Generalization Across Physical Conditions}{Generalization Across Physical Conditions}}
\label{sec:extended}

\begin{table*}[t]
\centering
\caption{Group Means of Scene-Level Metrics on the Extended Dataset}
\label{tab:extension}
\tablefont
\begin{tabular}{@{}ccccccc@{}}
\toprule
 & \multicolumn{2}{c}{Scene-level SSIM} &
 \multicolumn{2}{c}{Active-bin magnitude error} &
 \multicolumn{2}{c@{}}{Energy-fraction $\ell_1$ error}\\
\cmidrule(lr){2-3}\cmidrule(lr){4-5}\cmidrule(l){6-7}
Test group & RaDiGen & Retrieval & RaDiGen & Retrieval & RaDiGen & Retrieval\\
\midrule
\multicolumn{7}{@{}c@{}}{\textit{No parameter interpolation}}\\
All values observed & \textbf{0.7423} & 0.5904 & 0.0984 & \textbf{0.0901} & 0.0386 & \textbf{0.0054}\\
\midrule
\multicolumn{7}{@{}c@{}}{\textit{Single-parameter interpolation}}\\
Body height & \textbf{0.6566} & 0.4802 & \textbf{0.1051} & 0.2359 & 0.0368 & \textbf{0.0032}\\
Walking speed & \textbf{0.5676} & 0.3357 & \textbf{0.1311} & 0.6667 & 0.0389 & \textbf{0.0259}\\
Initial range & \textbf{0.6902} & 0.6327 & \textbf{0.4264} & 0.4845 & \textbf{0.1850} & 0.3076\\
Aspect angle & \textbf{0.6044} & 0.4856 & \textbf{0.1104} & 0.3029 & 0.0352 & \textbf{0.0134}\\
Radar height & \textbf{0.7092} & 0.6175 & 0.0950 & \textbf{0.0346} & 0.0391 & \textbf{0.0029}\\
\bottomrule
\end{tabular}\par
\smallskip
{\footnotesize The test without parameter interpolation contains 250 scenes, and each interpolation group contains 60.
Active bins contain at least 1\% of the reference energy.
Boldface marks the better result in each RaDiGen--retrieval pair.}\par
\end{table*}

\begin{figure}[!t]
\centering
\includegraphics[width=\columnwidth]{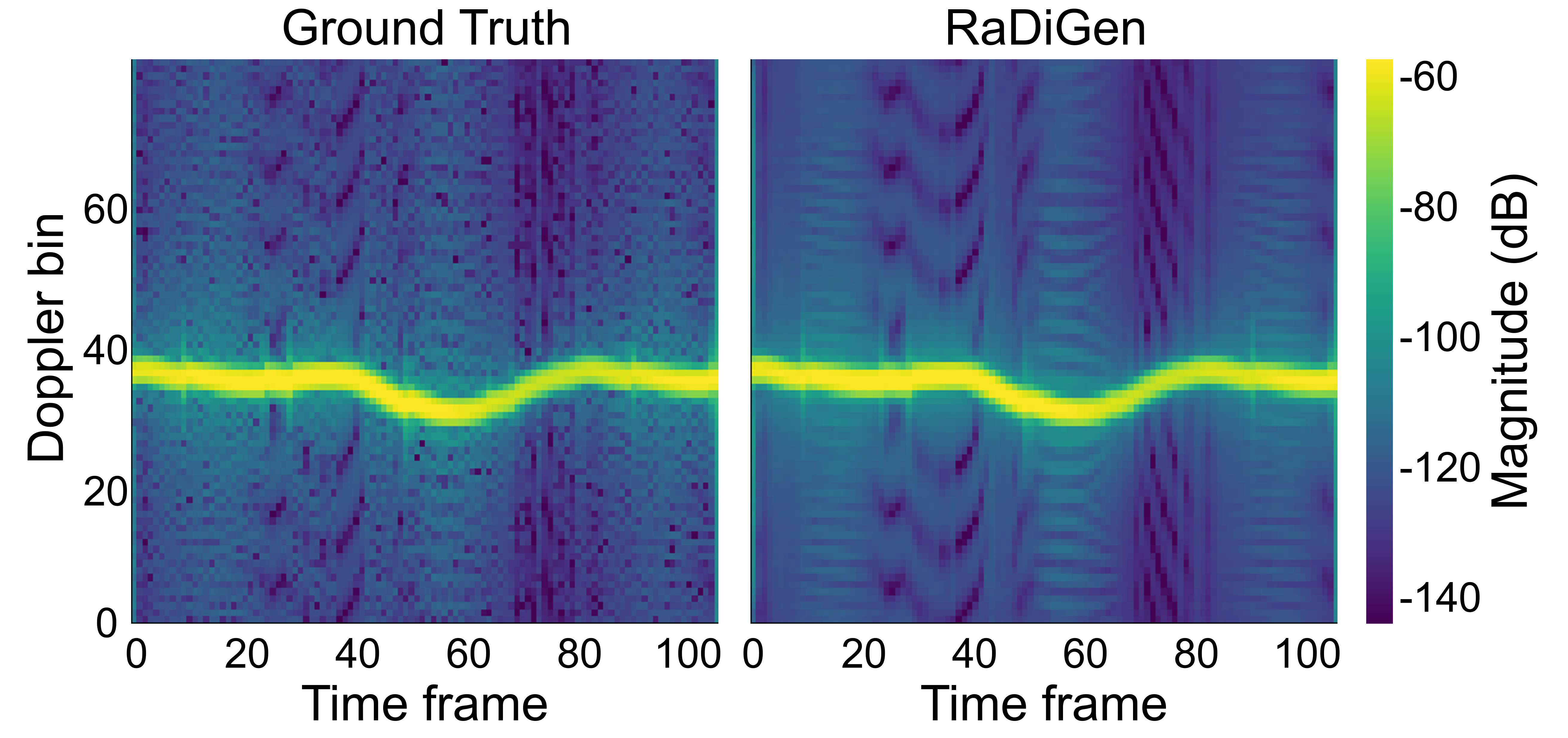}
\par\vspace{-4pt}
\caption{Head (P6) spectrograms at bin~14 in the test without parameter interpolation.
Ground truth (left) and RaDiGen (right) share a dB scale and time axis.
The scene-level SSIM is $0.7415$.}
\label{fig:extended-regular}
\end{figure}

\begin{figure}[!t]
\centering
\includegraphics[width=0.9\columnwidth]{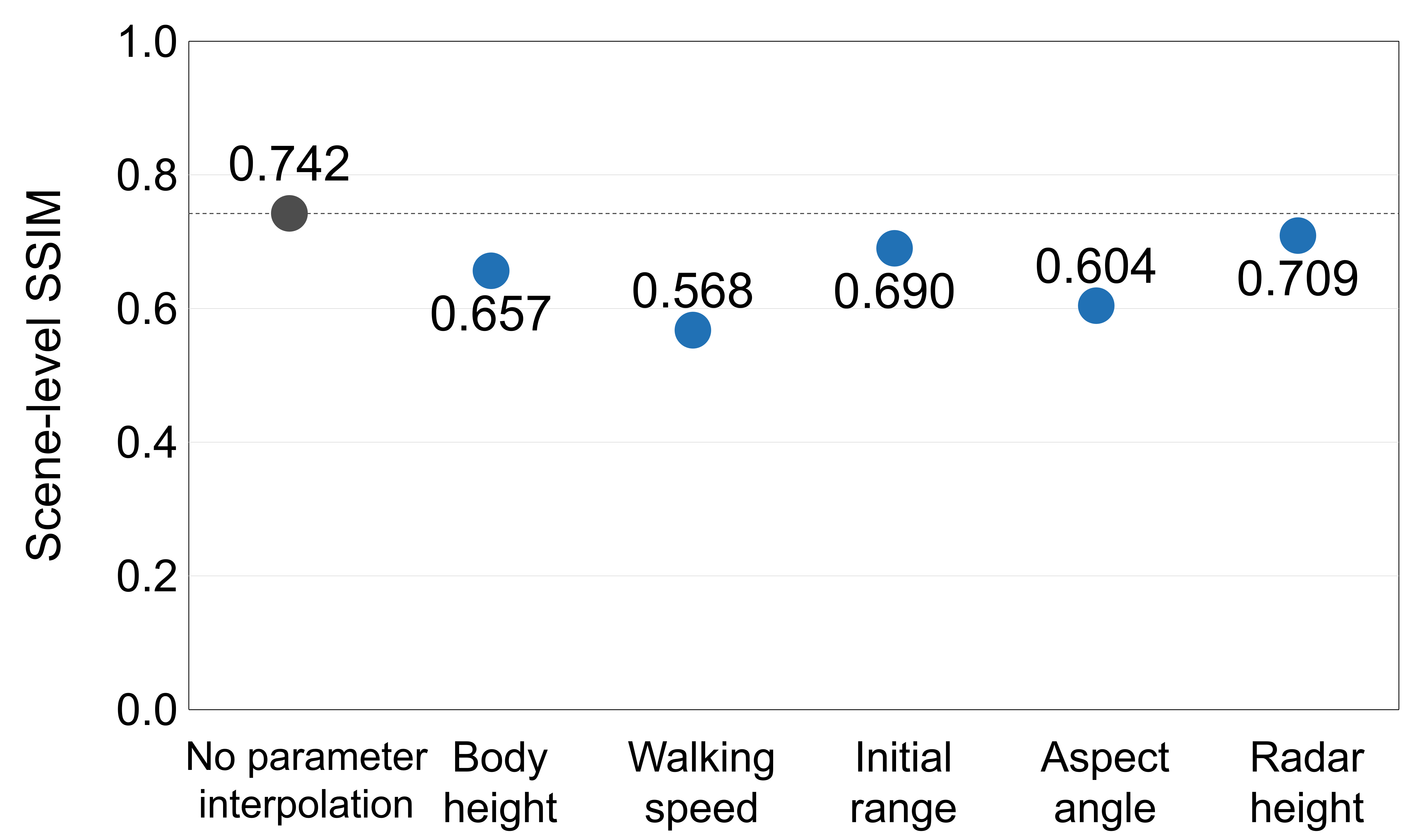}
\caption{Mean scene-level SSIM for the test without parameter interpolation and the five single-parameter interpolation groups.
The dashed line marks the mean without interpolation ($0.7423$).}
\label{fig:extended-ssim}
\end{figure}

\begin{figure}[t]
\centering
\includegraphics[width=0.9\columnwidth]{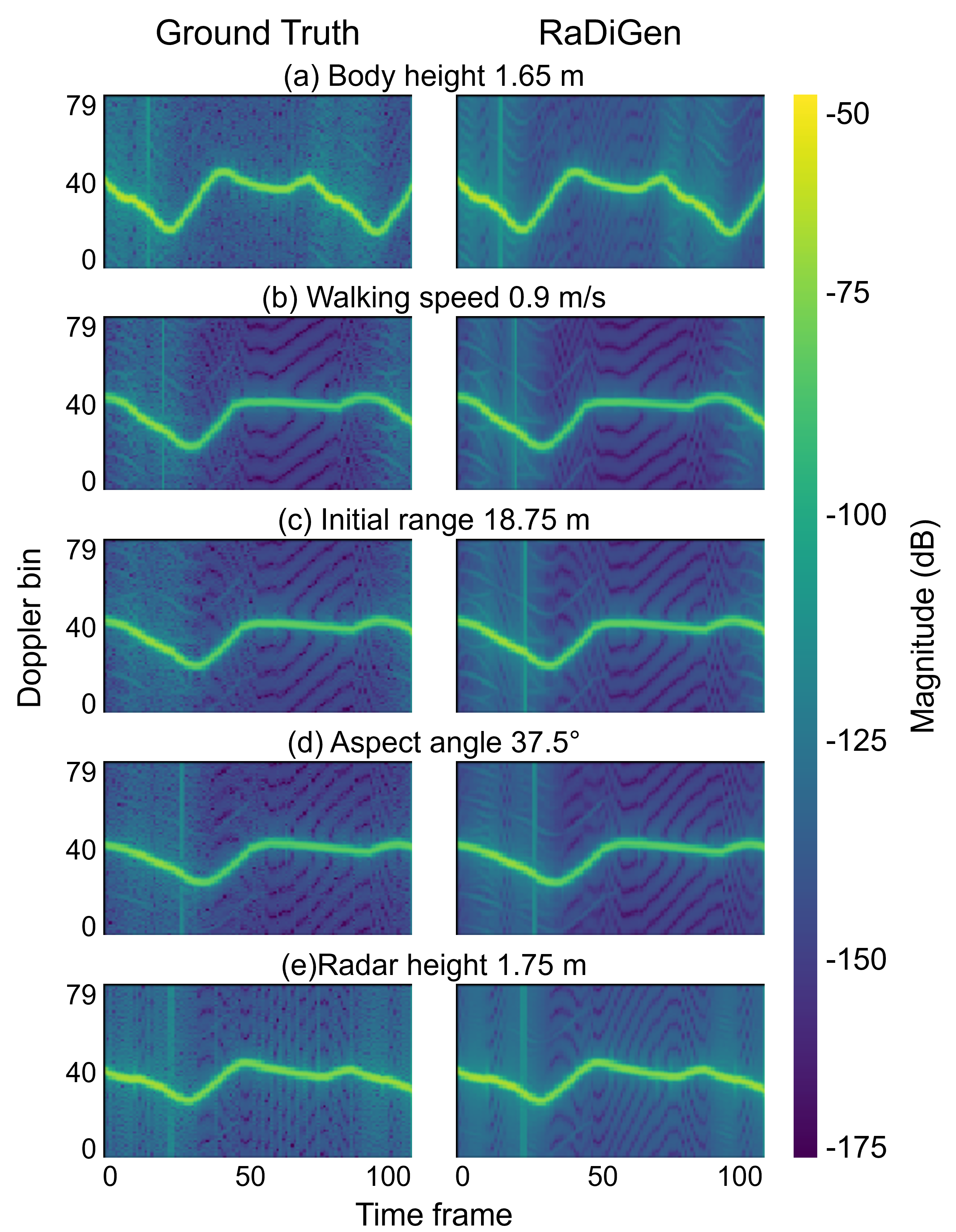}
\caption{Left-foot spectrograms for the five single-parameter interpolation groups.
Each row pairs the ground truth (left) and RaDiGen output (right) on a shared dB scale.
From (a) to (e), the interpolated values are body height 1.65~m, walking speed 0.9~m/s, initial range 18.75~m, aspect angle $37.5^\circ$, and radar height 1.75~m.
Rows (a) and (e) show bin~14, and rows (b)--(d) show bin~13.
Other conditions may vary across rows.}
\label{fig:foot-conditions}
\end{figure}

We assess generalization on the extended dataset using the test without parameter interpolation and the single-parameter interpolation test.
Table~\ref{tab:extension} reports spectral, magnitude, and energy-allocation fidelity for the two tests and the five interpolation groups.

In the test without parameter interpolation, RaDiGen reproduces spectral structure more accurately than training-sample retrieval.
RaDiGen achieves a group mean scene-level SSIM of $0.7423$, compared with $0.5904$ for retrieval.
Retrieval has slightly lower active-bin magnitude error ($0.0901$ versus $0.0984$) and lower energy-fraction $\ell_1$ error ($0.0054$ versus $0.0386$), so the spectral advantage does not extend to every metric.

An example from the test without parameter interpolation illustrates the local spectral agreement behind the group mean.
Fig.~\ref{fig:extended-regular} shows a representative head example at bin~14; its scene-level SSIM is $0.7415$.
The generated ridge follows the reference dip and recovery, while the weaker background is smoother.
The scene-level score aggregates body parts, bins, and draws and does not describe this single displayed spectrogram.

Accuracy varies across the five groups in the single-parameter interpolation test.
Fig.~\ref{fig:extended-ssim} compares their mean SSIM with the mean for the test without parameter interpolation ($0.7423$).
Walking-speed interpolation has the lowest mean scene-level SSIM, $0.5676$, among the five interpolation groups.
RaDiGen exceeds retrieval in SSIM in all five interpolation groups, but retrieval has lower energy-fraction $\ell_1$ error in four groups.
Initial-range interpolation has the largest RaDiGen active-bin magnitude error, $0.4264$, and energy-fraction $\ell_1$ error, $0.1850$, compared with $0.0984$ and $0.0386$ in the test without parameter interpolation.
Although both initial-range errors are below the corresponding retrieval values (Table~\ref{tab:extension}), they indicate a substantial loss of magnitude fidelity relative to the test without parameter interpolation.
These are group-level results across different scenes, rather than controlled estimates of parameter sensitivity with all other conditions fixed.

The five left-foot examples show which local structures remain accurate despite the group-level degradation.
In Fig.~\ref{fig:foot-conditions}(a), both spectra retain the two pronounced minima of the 1.65-m height example; panel~(b) reproduces the large dip and subsequent plateau at 0.9~m/s.
Panels~(c)--(e) likewise retain the main dip and recovery under the three observation conditions.
Across the examples, the generated background lacks part of the fine reference texture.
A visually similar ridge therefore does not establish accurate magnitude or energy allocation.

\begin{figure}[!t]
\centering
\includegraphics[width=0.98\columnwidth]{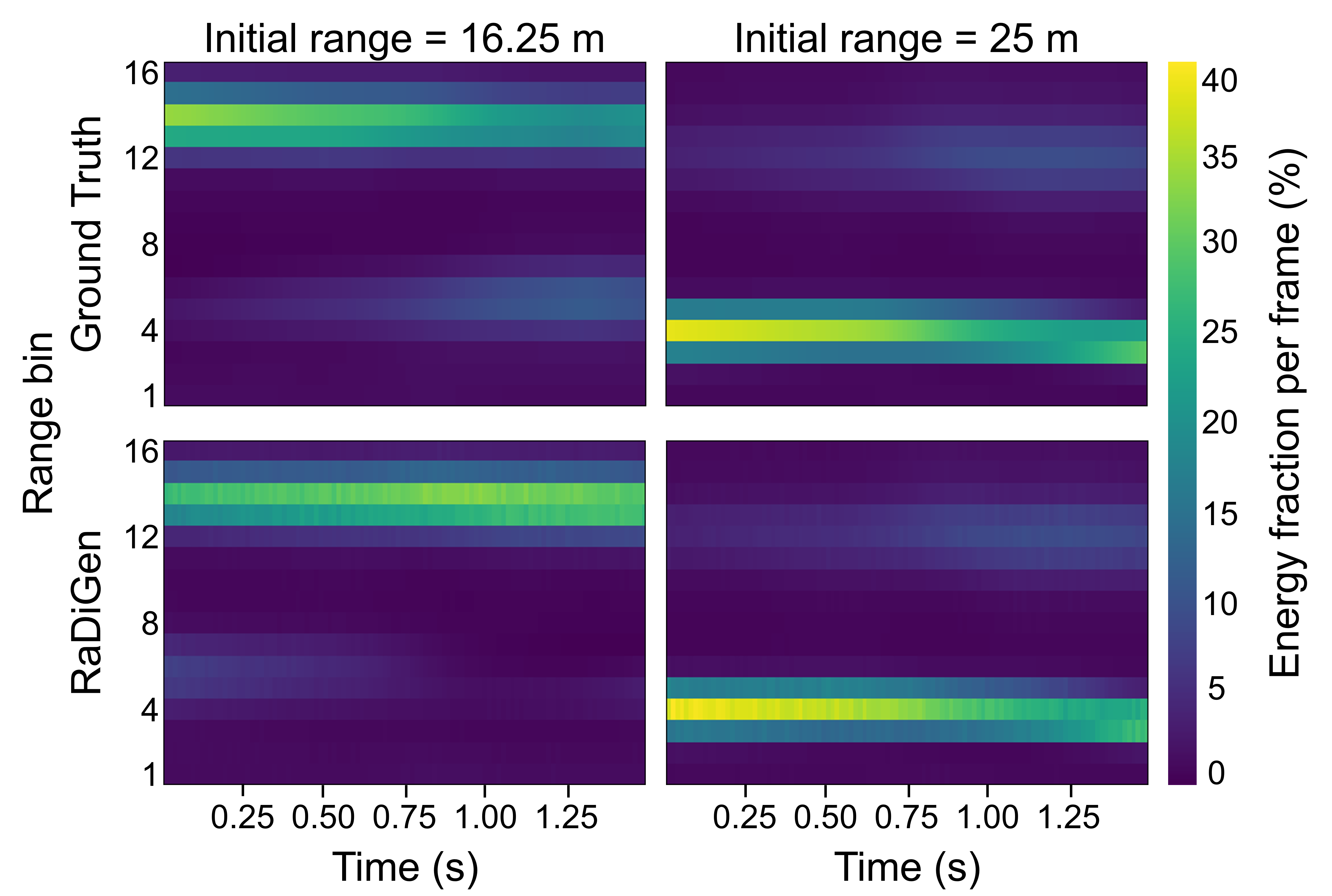}
\caption{Framewise energy fractions for the head at initial ranges of 16.25~m (left) and 25~m (right).
The top and bottom rows show the ground truth and RaDiGen, respectively.
Both scenes share the other physical conditions, and both generations use the same initial noise draw.
Percentages are normalized over 16 bins per frame and plotted on a common scale in stored FFT order.}
\label{fig:range-pair}
\end{figure}
The paired initial-range example further distinguishes matching the dominant channel from matching its time evolution.
Fig.~\ref{fig:range-pair} compares two head scenes with the other physical conditions matched and one shared initial noise draw.
RaDiGen places the strongest band in the reference-dominant stored bin for each scene.
At 25~m, both maps show a decreasing fraction in bin~4 and an increasing fraction in bin~3 toward the observation end.
At 16.25~m, the reference fraction in bin~14 decreases while the generated fraction remains high late in the observation.
This pair illustrates partial agreement in relative energy allocation, while its framewise normalization does not assess total magnitude accuracy.

\subsection{Complex Radar Data Reconstruction}
\label{sec:reconstruction_results}

\begin{table}[!t]
\caption{Mean Reconstruction Errors for Reference and Estimated Phase}
\label{tab:reconstruction}
\centering
\tablefont
\setlength{\tabcolsep}{3pt}
\begin{tabular}{@{}cccc@{}}
\toprule
\shortstack[c]{Magnitude\\source} & \shortstack[c]{Phase\\source} &
\shortstack[c]{Complex echo\\relative $\ell_2$ error} & \shortstack[c]{Input-magnitude\\error}\\
\midrule
Original reference & Reference & \textbf{6.94}\(\times10^{-8}\) & \textbf{2.03}\(\times10^{-8}\)\\
Clipped reference & Reference & 1.356\(\times10^{-3}\) & 2.120\(\times10^{-4}\)\\
Generated & Reference & 0.1514 & 0.0191\\
\midrule
Original reference & Griffin--Lim & 7.4464 & 0.1519\\
Generated & Griffin--Lim & 7.0274 & 0.1392\\
\bottomrule
\end{tabular}\par
\smallskip
{\footnotesize Complex echo error uses one global phase alignment.
Input-magnitude error is normalized by the norm of the supplied linear STFT magnitude.
Boldface marks the lowest error in each column.}\par
\end{table}
\setlength{\textfloatsep}{10pt}

Complex reconstruction is assessed in two stages: first holding reference phase fixed to isolate magnitude errors, then estimating phase to test recovery without reference phase.
Unlike Section~\ref{sec:results}-\ref{sec:magnitude_fidelity}, the first stage measures how magnitude errors propagate to the reconstructed complex echo.
The original reference magnitude and phase reconstruct the echo to numerical precision (Table~\ref{tab:reconstruction}).
Clipped reference magnitudes raise the complex relative error to \sci{1.356}{-3}, and generated magnitudes raise it to $0.1514$.
Reference phase is diagnostic information unavailable during independent generation.

The second stage shows that the tested phase estimator does not recover the reference complex echo accurately, even with reference magnitudes.
Using Griffin--Lim, mean complex relative errors are $7.4464$ with original reference magnitudes and $7.0274$ with generated magnitudes.
Both are large, and their ordering does not establish superior reconstruction from generated magnitudes.
As analyzed in Section~\ref{sec:recover}, per-bin magnitudes leave relative phases across bins undetermined, and the estimator supplies no additional cross-bin constraint.

Window compensation further amplifies errors at the fast-time endpoints.
For the reference-magnitude Griffin--Lim control, the mean complex error is already $1.5250$ relative to the windowed reference before compensation, with the first and last fast-time samples accounting for $75.1$\% of reconstructed energy.
Dividing by the small Hamming coefficients increases their energy share to $91.4$\% and the complex error to $7.4464$.
Reapplying the window attenuates these endpoint errors, helping explain the lower recomputed input-magnitude error of $0.1519$.
This numerical amplification is distinct from the phase ambiguity: neither a relatively small input-magnitude error nor an invertible processing chain guarantees agreement with the reference complex signal.

\subsection{Limitations}
\label{sec:limitations}

The reported results are based on simulated human motion data.
The test without parameter interpolation and the single-parameter interpolation test on the extended dataset use held-out scenes; they do not establish extrapolation or arbitrary unseen combinations.
RaDiGen is trained separately on the base dataset and the extended dataset, so their aggregate scores do not establish a controlled performance change.

Complex reconstruction remains limited by the phase information absent from the generated representation.
Thus, magnitude fidelity and accurate recovery of the reference complex signal remain distinct requirements.

\FloatBarrier

\section{CONCLUSION}
\label{sec:conclusion}

This work develops RaDiGen to investigate conditional radar data generation through intermediate representations and their use in complex data reconstruction.
Separate range-bin processing preserves range information, while the conditional generation module jointly generates data for all range channels under a shared condition label.
The mean SSIM of $0.8149$ on the test set of the base dataset supports the feasibility of generating intermediate representations for specified condition labels.
RaDiGen trained on the extended dataset achieves a mean scene-level SSIM of $0.7423$ in the test without parameter interpolation, while the single-parameter interpolation test shows differing losses in spectral and magnitude fidelity.

Such generation could augment measured radar datasets, especially for combinations of body part, height, and observation geometry with few available samples.
Although this work has made progress in radar data generation, some limitations remain.
The current intermediate representation alone does not guarantee unique recovery of the original complex radar data.
Future work will test this approach with measured radar data and assess whether the augmented datasets improve downstream human sensing performance.

\section*{ACKNOWLEDGMENT}
All research ideas, experimental designs, data, and result analyses were conducted independently by the authors.
We used OpenAI GPT to assist with code review, checking consistency between the code and mathematical formulations, and language polishing.
The application scenario illustrations in Fig.~\ref{fig:scenario} were generated using OpenAI GPT.
We reviewed all outputs and take full responsibility for the final paper, code, and reported results.

\begingroup
\bibliographystyle{IEEEtaes}
\bibliography{references}
\endgroup

\begin{IEEEbiography}
[{\includegraphics[width=1in,height=1.25in,clip,keepaspectratio]{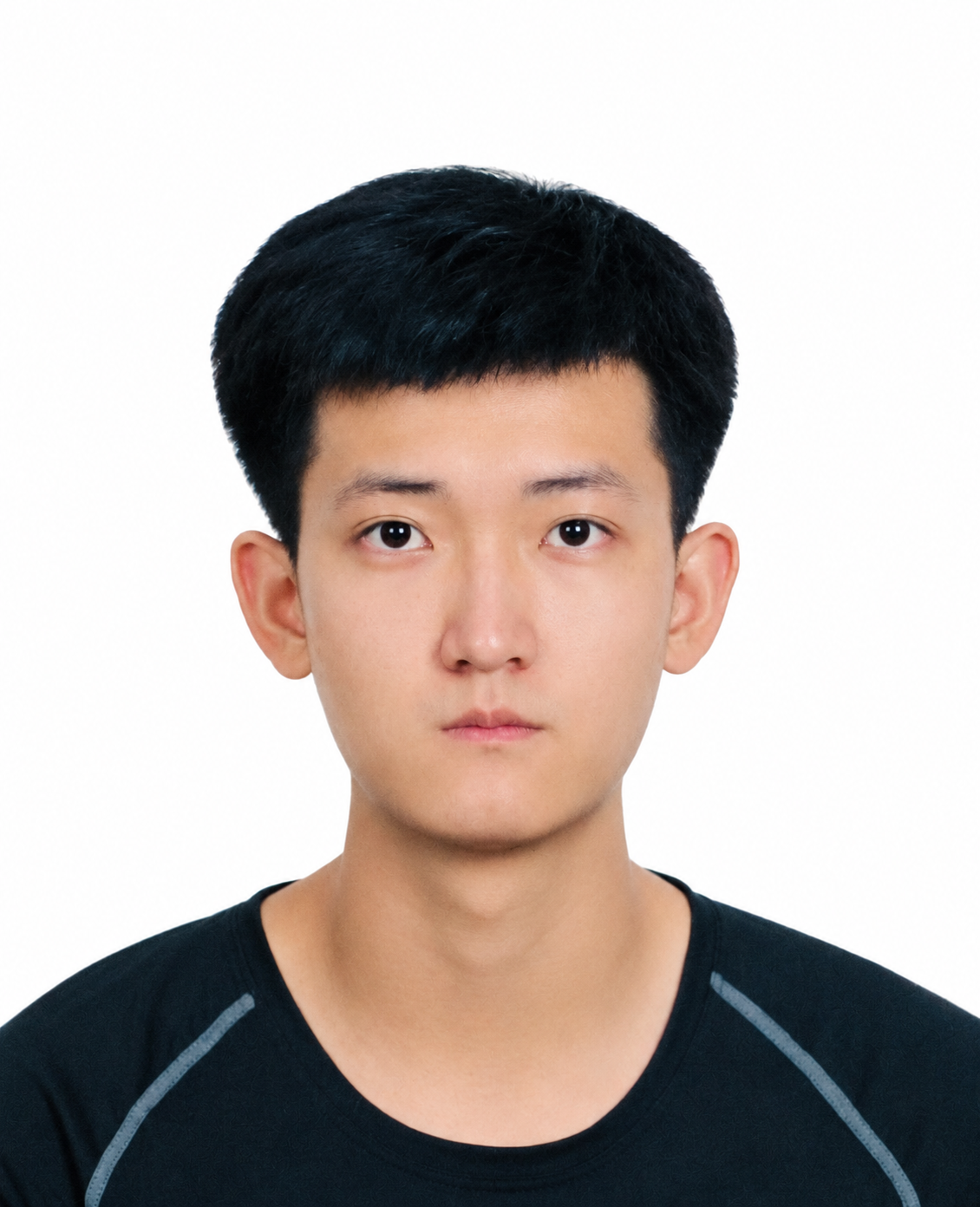}}]
{Anming Bai}
received the B.E. degree in Electronic Information Engineering
from Beijing Institute of Technology, Beijing, China, in 2026.
He is currently working toward the M.S. degree with the School
of Information and Electronics, Beijing Institute of Technology,
Beijing, China.

His research interests include wireless human sensing,
radar signal processing, and generative models.
\end{IEEEbiography}

\begin{IEEEbiography}
[{\includegraphics[width=1in,height=1.25in,clip,keepaspectratio]{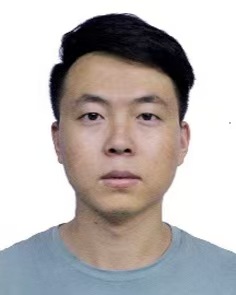}}]
{Wei Ren}
(Member, IEEE) received the B.S. degree from the Department of
Precision Instrument, Tsinghua University, Beijing, China, in
2015, and the Ph.D. degree from the School of Information and
Electronics, Beijing Institute of Technology, Beijing, China,
in 2021.
He was also a visiting student with the Department of
Electrical Engineering and Computer Science, The University of
Tennessee, Knoxville, TN, USA, from 2019 to 2020.

He is currently working as a Postdoctoral Fellow with the
Department of Computer Science, City University of Hong Kong. 
His research interests include wireless human sensing,
radar waveform design, radar signal processing, and deep
learning.
\end{IEEEbiography}

\begin{IEEEbiography}
[{\includegraphics[width=1in,height=1.25in,clip,keepaspectratio]{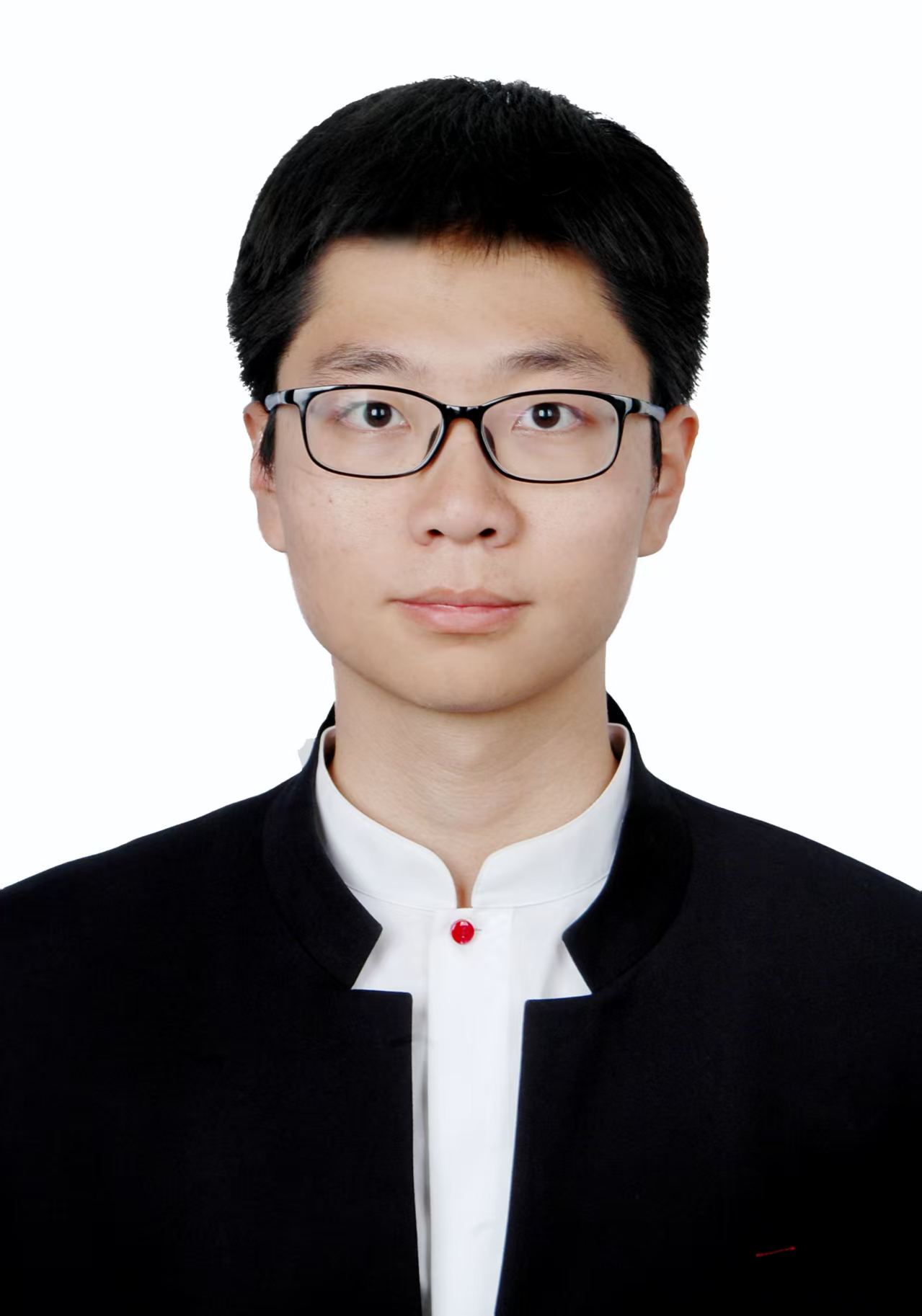}}]
{Huageng Liu}
received the B.S. and M.S. degrees from Beijing Institute of
Technology, Beijing, China, in 2019 and 2022, respectively.
He is currently working toward a Ph.D. degree in the School
of Mathematics and Statistics, Beijing Institute of Technology,
Beijing, China.

His current research interests include radar target detection
and distributed array signal processing.
\end{IEEEbiography}

\begin{IEEEbiography}
[{\includegraphics[width=1in,height=1.25in,clip,keepaspectratio]{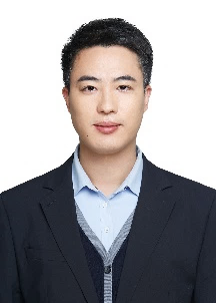}}]
{Shaoqiang Chang}
received the B.E. degree in Electronics and Information
Engineering from Shenyang Aerospace University, Shenyang,
China, in 2013, and the Ph.D. degree in Signal and Information
Processing from Beijing Institute of Technology (BIT),
Beijing, China, in 2019.

From 2019 to 2021, he was a Postdoctoral Researcher with
the Department of Information and Electronics, BIT, Beijing,
China.
Since 2022, he has been a Faculty Member with BIT,
where he is currently an Associate Professor.
His research
interests include wideband high-resolution and distributed
radar systems, waveform design, and signal processing.
\end{IEEEbiography}

\begin{IEEEbiography}[{\includegraphics[width=1in,height=1.25in,clip,keepaspectratio]{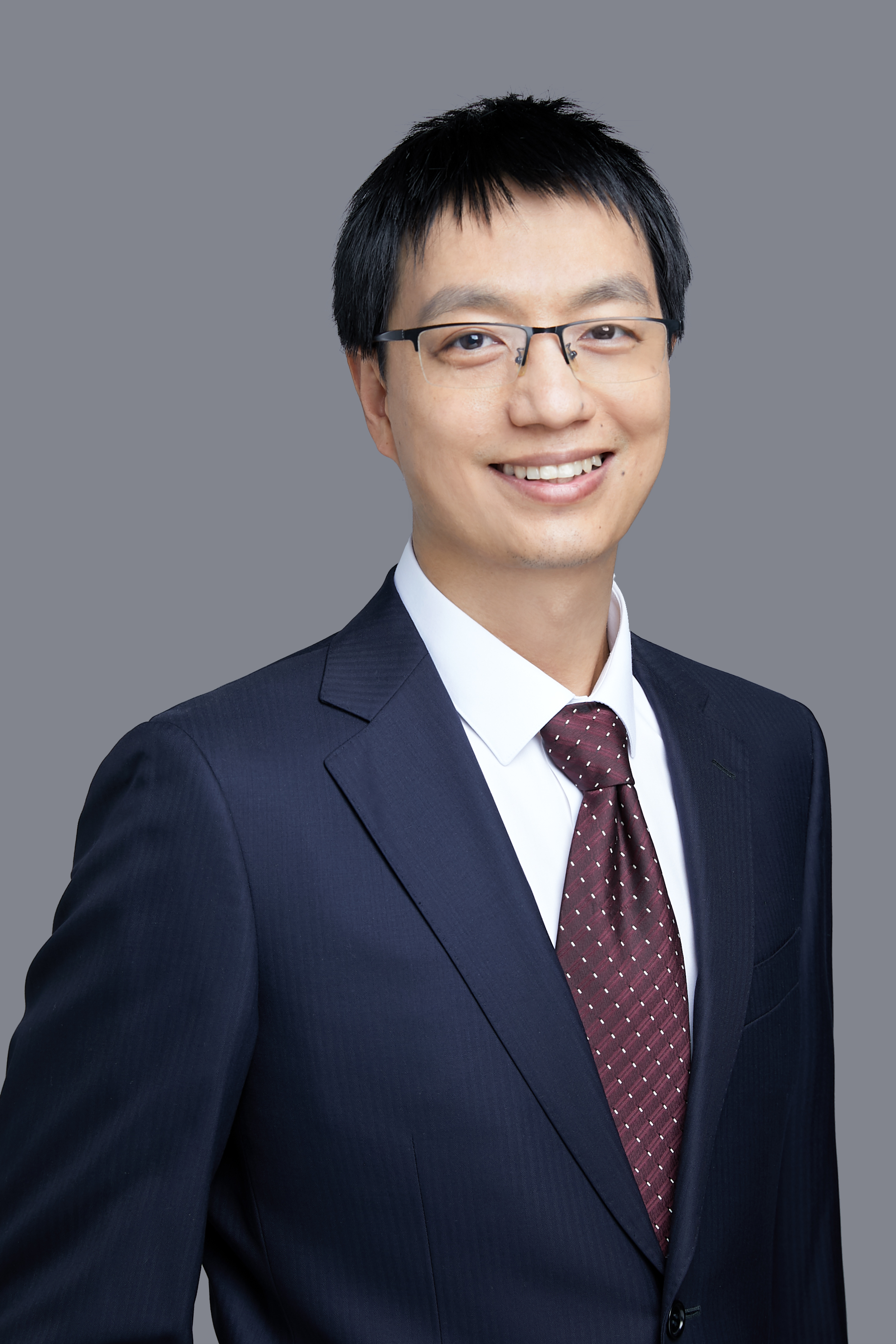}}]{Quanhua Liu}(Senior Member, IEEE) was born in Fujian, China, in 1982. He received a B.S. degree in telecommunications engineering from the Beijing Information Technology Institute, Beijing, China, in 2005 and a Ph.D. degree in target detection and recognition from the Beijing Institute of Technology, Beijing, China, in 2010.

From 2010 to 2011, he was a postdoctoral researcher with the Antenna and Microwave Laboratory at the University of Tennessee, Knoxville, TN, USA. Since 2011, he has been a faculty member at Beijing Institute of Technology, where he is currently a full professor. His research interests include wideband radar signal processing and distributed radar systems.
\end{IEEEbiography}

\end{document}